\RequirePackage{fix-cm}
\documentclass[11pt,letterpaper,twoside]{article}
\usepackage[hmargin=1in,top=1.02in,bottom=0.83in,
            headheight=14pt,headsep=7pt,footskip=22pt]{geometry}
\usepackage{amsmath,amssymb,amsthm,mathtools,bm}
\usepackage{graphicx,booktabs,multirow,array,xcolor,enumitem,microtype}
\usepackage{setspace,titlesec,fancyhdr}
\usepackage[algo2e,ruled,vlined,linesnumbered]{algorithm2e}
\usepackage{natbib}
\bibpunct[, ]{(}{)}{,}{a}{}{,}

\fancypagestyle{titlepage}{%
  \fancyhf{}\fancyfoot[C]{\normalfont\fontsize{8}{10}\selectfont\thepage}%
  }
\titleformat{\section}{\bfseries\fontsize{13}{16}\selectfont}{\thesection.}{1em}{}
\titleformat{\subsection}{\bfseries\normalsize}{\thesubsection.}{0.75em}{}
\titlespacing*{\section}{0pt}{1.1\baselineskip}{0.2\baselineskip}
\titlespacing*{\subsection}{0pt}{0.8\baselineskip}{0.15\baselineskip}

\newtheorem{assumption}{Assumption}
\newtheorem{proposition}{Proposition}
\newtheorem{theorem}{Theorem}
\theoremstyle{remark}
\newtheorem{remark}{Remark}

\newcommand{\authorentry}[3]{%
  {\fontsize{11}{14}\selectfont #1\par}%
  {\fontsize{8}{10}\selectfont #2, \href{mailto:#3}{#3}\par}\vspace{6pt}}

\newcommand{\E}{\mathbb E}
\newcommand{\Pp}{\mathbb P}
\newcommand{\R}{\mathbb R}
\newcommand{\one}{\mathbf 1}

\newcommand{\argmin}{\operatorname*{arg\,min}}

\newcommand{\Var}{\operatorname{Var}}

\newcommand{\Op}{O_p}

\usepackage{hyperref}
\hypersetup{colorlinks=true,linkcolor=blue,citecolor=blue,urlcolor=black}

\usepackage{tikz}
\usetikzlibrary{decorations.pathmorphing,positioning,patterns,snakes}
\tikzset{
  sampling input/.style={
    inner sep=3pt
  },
  sampling half/.style={
    draw,
    dashed,
    rounded corners=2pt,
    line width=0.6pt,
    minimum width=3.75cm,
    minimum height=1.25cm,
    align=center,
    inner sep=5pt
  },
  sampling all/.style={
    draw,
    rounded corners=3pt,
    line width=0.6pt,
    minimum width=4.25cm,
    minimum height=3.35cm
  },
  sampling statistic/.style={
    inner sep=3pt,
    align=center
  },
  sampling result/.style={
    inner sep=3pt,
    font=\normalsize\bfseries
  }
}

\newcolumntype{L}[1]{>{\raggedright\arraybackslash}p{#1}}

\begin{document}
\thispagestyle{titlepage}
\vspace*{69pt}
\begingroup
\setstretch{1}
\centering
{\fontsize{20}{24}\selectfont Efficient Nested Simulation for Estimating the Conditional Value-at-Risk of a Conditional Expectation\par}
\vspace{16pt}
\authorentry{Guo Liang}
  {Department of Data and Systems Engineering, The University of Hong Kong, Hong Kong, China}
  {liangguo@hku.hk}
\authorentry{Shaochong Lin}
  {Department of Data and Systems Engineering, The University of Hong Kong, Hong Kong, China}
  {shaoclin@hku.hk}
\authorentry{Zuo-Jun Max Shen}
  {Faculty of Engineering \& Faculty of Business and Economics, The University of Hong Kong, Hong Kong, China}
  {maxshen@hku.hk}
\authorentry{Kun Zhang}
  {School of Information, Renmin University of China, Beijing, China}
  {kunzhang@ruc.edu.cn}
\endgroup

\vspace{9pt}
\begingroup
\setstretch{1}\fontsize{9}{15.5}\selectfont
\leftskip=18pt \rightskip=18pt \parindent=8pt
In this paper, we study conditional value-at-risk (CVaR) of a conditional expectation that is available only through simulation. Conventional nested simulation estimators balance outer sampling error against inner simulation bias and attain mean-square error (MSE) of order $\Gamma^{-2/3}$ for simulation budget $\Gamma$ under standard smoothness conditions. To recover the canonical Monte Carlo rate, we first construct an unbiased estimator of the hockey-stick transform of a conditional expectation by randomizing the number of inner replications. Exploiting the variational representation of CVaR in terms of the hockey-stick loss, we then develop estimators of CVaR. Our procedure combines median-based localization, which guards against occasional poorly localized VaR estimates, with cross-fitting, which separates threshold estimation from value evaluation. Under suitable regularity conditions, we prove that the proposed CVaR estimator achieves a canonical MSE, establish a central limit theorem, and construct asymptotically valid confidence intervals. To improve finite-budget performance, we further introduce an antithetic implementation that mitigates the variance inflation induced by randomization. Numerical experiments confirm the predicted rate improvement and demonstrate favorable finite-budget performance in both estimation accuracy and confidence-interval efficiency.\par
\vspace{5pt}
\hyphenpenalty=10000\noindent\textit{Key words}: conditional value-at-risk; nested simulation; randomized multilevel Monte Carlo; median localization; cross-fitting\par
\endgroup
\vspace{6pt}
\hrule height 0.6pt
\clearpage

\section{Introduction}\label{sec:introduction}
Many risk and operational decisions depend on a loss or performance measure that is defined conditionally on an uncertain future state and cannot be evaluated analytically. For example, in portfolio risk management, a random vector $X$ specifies the market state at a future risk horizon, whereas the loss in that scenario is a conditional value $L(X)=\E[Y|X]$ obtained by simulating subsequent cash flows or instrument payoffs \citep{gordy2010}. The same nested structure arises whenever system performance must be evaluated conditional on an uncertain operating environment, e.g., input uncertainty quantification \citep{LamQian2022IU}. Because capital and safety decisions are driven by adverse scenarios, the relevant target is often not the mean response but the severity of its upper tail. We therefore study the level-$\alpha$ conditional value-at-risk (CVaR) of $L(X)$, which measures average loss beyond the corresponding value-at-risk (VaR) threshold \citep{rockafellar2000, hongreview2014}.

If $L(X)$ were observed directly, the optimization representation (see \eqref{eq:population-objective}) would reduce CVaR estimation to a one-dimensional sample-average approximation (SAA) with mean-square error (MSE) of order $n^{-1}$ for $n$ scenarios \citep[see, e.g.,][]{hongliu2011,hongreview2014}. However, in nested simulation, each $L(X)$ is replaced by an average of $m$ inner replications, and the resulting inner simulation noise introduces bias into the estimated CVaR. Under standard smoothness conditions, the conventional estimator has MSE of order $n^{-1}+m^{-2}$, where the two terms represent outer sampling variance and squared inner bias. With total simulation work $\Gamma=nm$, balancing these errors gives the slower rate $\Gamma^{-2/3}$ \citep{gordy2010,broadie2011}.

Research on nested estimation has recovered efficiency by exploiting information that standard nested simulation method ignores. For large loss probabilities, sequential allocation concentrates inner replications on scenarios whose conditional means are close to the prescribed tail threshold \citep{broadie2011}, while bootstrap-based procedures make the outer-inner allocation data-driven \citep{zhang2021}. Metamodeling methods share information across scenarios by estimating the response surface $x\mapsto L(x)$ through least-squares regression \citep{broadie2015}, kernel smoothing \citep{hong2017}, or kernel ridge regression \citep{wang2024}. However, their performance depends on the approximation structure, smoothness, and effective dimension of that surface. Jackknife constructions instead cancel leading terms in the bias expansion and thereby improve the convergence rate without explicitly modeling the unknown conditional expectation \citep{liang2024}. Inference procedures have also been developed for conventional nested estimators by increasing the inner sample size \citep{zhu2020risk} or incorporating their approximation bias into the sampling allocation and limiting distribution \citep{cheng2022}. 

Recently, multilevel Monte Carlo methods replace a single inner sample size by a hierarchy of increasingly accurate approximations. Under this framework, \cite{gileshajiali2019} obtain $O(\varepsilon^{-2})$ complexity for CVaR estimation and propose a stochastic root-finding procedure for VaR, while leaving the theoretical analysis of that procedure open. Randomized multilevel debiasing provides a complementary route by sampling an unbounded level and inverse-probability weights the corresponding correction so that the telescoping expectation is exact \citep{rhee2015}. Applied at a predetermined threshold $u$, this randomized principle yields an unbiased estimator $Z(u)$ of the excess expectation loss (EEL) $\E[(L(X)-u)^+]$ with finite variance and finite expected work under suitable conditions. Averaging independent copies of $Z(u)$ can therefore attain $O(\Gamma^{-1})$ MSE at any fixed $u$. 

However, a fixed-threshold estimator does not yet provide an efficient estimator of CVaR. Through the Rockafellar-Uryasev representation, CVaR is obtained by minimizing $u+(1 - \alpha)^{-1}\E[(L(X)-u)^+]$ over $u$, with the optimizer equal to the unknown VaR. The natural next step is therefore to replace the EEL at every $u$ by an average of $Z(u)$ and minimize the resulting randomized objective. To the best of our knowledge, no existing work combines such exact, untruncated, fixed-threshold debiasing with optimization over the unknown VaR and establishes regular-MSE guarantees and feasible inference for the resulting optimized CVaR estimator. Therefore, how to establish this connection is the central problem addressed in this paper.

In particular, extending fixed-threshold debiasing to CVaR optimization suffers from two difficulties. First, a VaR estimator can be accurate with high probability yet occasionally be poorly localized, and these rare errors may dominate the MSE of the resulting CVaR estimator. Second, using the same randomized sample to select the VaR threshold and evaluate the CVaR objective creates selection-evaluation dependence, allowing the selected threshold to adapt to the simulation noise used in its evaluation. We address the first problem by taking the median of blockwise VaR estimates and the second by cross-fitting threshold estimation and objective evaluation. Although median aggregation and sample splitting are established statistical instruments \citep{mak1999,homem2014,chernozhukov2018,lecue2020}, their combination makes fixed-threshold debiasing compatible with optimization over the unknown VaR.

Specifically, the main contributions of this paper are as follows:

\begin{enumerate}
\item \emph{We develop an error decomposition that identifies why direct optimization of the randomized CVaR objective can fail.} The decomposition separates the error arising from estimation of the VaR threshold from the additional error induced by evaluating the randomized objective at a data-dependent threshold selected using the same sample. It reveals two sources of the instability of MSE, i.e., rare but poorly localized VaR estimates and selection-evaluation dependence in the optimized objective. Under the stated conditions, the direct method produces a consistent CVaR estimator, yet the estimator has infinite MSE at every finite sample size.

\item \emph{We propose a median-localized, cross-fitted estimator that restores the canonical Monte Carlo MSE rate.} Median aggregation of independent blockwise VaR estimates controls rare localization failures, while cross-fitting decouples threshold selection from objective evaluation. By combining these two techniques, we establish the canonical Monte Carlo rate of our proposed estimator. To support implementation, we also derive a work-variance criterion and a pilot procedure for selecting the randomization exponent.

\item \emph{We develop feasible inference for the optimized CVaR estimator.} We establish a central limit theorem for the median-localized, cross-fitted estimator and construct a consistent estimator of its asymptotic variance. Together, these results yield confidence intervals (CIs) that are computable directly from the randomized simulation output and attain asymptotically correct coverage. Thus, our inference theory complements the MSE guarantee with an implementable assessment of statistical uncertainty.

\item \emph{We provide a comprehensive numerical evaluation of the proposed method.} Experiments in a Gaussian nested model and two option portfolios examine the bias, variance, and MSE of the competing estimators. The results support the predicted MSE behavior while also documenting the finite-budget tradeoff with conventional nested simulation. We further evaluate the empirical coverage and length of the proposed CIs, thereby assessing both point estimation and statistical inference rather than relying on convergence rates alone.
\end{enumerate}

The remainder of the paper is organized as follows. Section~\ref{sec:preliminaries} formulates the nested CVaR estimation problem. Section~\ref{sec:fixed-threshold} develops the randomized debiasing construction at a fixed threshold. Section~\ref{sec:naive} analyzes the direct estimator obtained by optimizing the randomized objective, derives its error decomposition, and characterizes the distinction between the consistency and MSE behavior. Section~\ref{sec:repair} introduces the median-localized, cross-fitted estimator, establishes its MSE and asymptotic distribution, and develops the corresponding variance estimator and CIs. Section~\ref{sec:additional} discusses parameter selection and variance reduction. Section~\ref{sec:experiments} reports numerical results for the Gaussian model and the European and barrier option portfolios, followed by conclusions in Section \ref{sec:conclusion}. Technical proofs and additional implementation details are provided in the appendices.

\section{Preliminaries}\label{sec:preliminaries}
In this paper, we consider estimating the conditional value-at-risk (CVaR) of a conditional expectation $L(X)$. Specifically, the CVaR is defined by
\begin{align}\label{eq:population-objective}
v_\alpha=\min_{u\in \R} \left\{u+\frac{1}{1-\alpha}\E[(L(X)-u)^+]\right\},
\end{align}
where $\alpha$ is a confidence level and $x^{+} = \max\{x,0\}$. Let $F_L$ denote the distribution function of $L(X)$. We define $u_\alpha = \inf\{u\in\R:F_L(u)\ge\alpha\}$ as the $\alpha$-quantile of $L(X)$. It follows from \cite{rockafellar2000} that $u_{\alpha}$ is a minimizer of \eqref{eq:population-objective}. For simplicity, in this paper, we substitute $\R$ in \eqref{eq:population-objective} with a sufficiently large interval $\mathcal{U}=[\underline{u},\overline{u}]$ so that it includes the optimal values of the unconstrained optimization problem, i.e., $\underline u<\overline u$ and $u_{\alpha} \in \mathcal{U}$.

\subsection{Standard Nested Simulation}\label{sec:SNS}
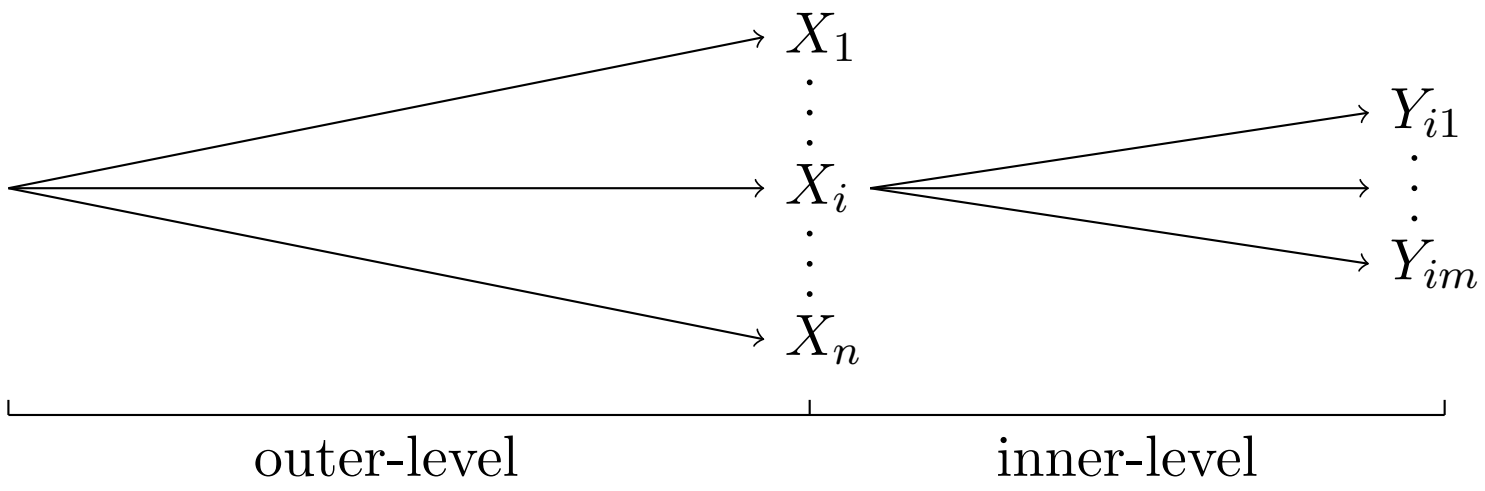
\begin{figure}[b!]
\begin{center}
\begin{tikzpicture}

\draw [->] (0,0) -- (5,1);
\draw [->] (0,0) -- (5,0);
\draw [->] (0,0) -- (5,-1);

\node [right] at (5,1) {$X_1$};
\node [right] at (5,0) {$X_i$};
\node [right] at (5,-1) {$X_n$};

\draw[fill] (5.3,0.7) circle [radius=0.012];
\draw[fill] (5.3,0.5) circle [radius=0.012];
\draw[fill] (5.3,0.3) circle [radius=0.012];

\draw[fill] (5.3,-0.7) circle [radius=0.012];
\draw[fill] (5.3,-0.5) circle [radius=0.012];
\draw[fill] (5.3,-0.3) circle [radius=0.012];

\draw [->] (5.7,0) -- (9,0.5);
\draw [->] (5.7,0) -- (9,0);
\draw [->] (5.7,0) -- (9,-0.5);

\node [right] at (9,0.5) {$Y_{i1}$};
\node [right] at (9,-0.5) {$Y_{im}$};

\draw[fill] (9.3,0.2) circle [radius=0.012];
\draw[fill] (9.3,0) circle [radius=0.012];
\draw[fill] (9.3,-0.2) circle [radius=0.012];

\draw [-] (0,-1.5) -- (9.5,-1.5);
\draw [-] (0,-1.5) -- (0,-1.4);
\draw [-] (5.3,-1.5) -- (5.3,-1.4);
\draw [-] (9.5,-1.5) -- (9.5,-1.4);

\node [below] at (2.5,-1.5) {outer-level};
\node [below] at (7.4,-1.5) {inner-level};

\end{tikzpicture}
\end{center}
\caption{Illustration of standard nested simulation} \label{fig:SNS}
\end{figure}

To estimate $v_\alpha$, the standard nested simulation (SNS) involves two levels shown in Figure \ref{fig:SNS}. Specifically, in the outer level, one generate $n$ independent and identically distributed (i.i.d.) samples $\{X_i: i=1,...,n\}$. In the inner level, given a outer-level sample $X_i$, one generate $m$ i.i.d. samples $\{Y_{ij}: j=1,...,m\}$. According to the law of large number, $L(X_i)$ (denoted by $\E[Y|X_i]$) can be estimated by the inner sample average $L_m(X_i) = m^{-1}\sum_{j=1}^{m}Y_{ij}$ and then $v_\alpha$ can be estimated by
\begin{align}\label{eq:SNS}
    \hat{v}_\alpha^{SNS} = \min_{u\in \mathcal{U}} \left\{u+\frac{1}{(1-\alpha)n}\sum_{i=1}^{n}\left[\left(L_m(X_i)-u\right)^+\right]\right\}.
\end{align}

Conditional on an outer-level sample $X_i$, each inner-level sample provides an unbiased but noisy observation of $L(X_i)$. Accordingly, we write $Y_{ij}=L(X_i)+Z_j(X_i)$, where the noise terms $\{Z_j(X_i):j\geq1\}$ are conditionally i.i.d. given $X_i$ and satisfy $\E[Z_j(X_i)|X_i]=0$. Then, the inner sample average can be expressed as $L_m(X_i)=L(X_i)+\bar{Z}_m(X_i)$, where $\bar{Z}_m(X)=m^{-1}\sum_{j=1}^m Z_j(X)$. By the strong law of large numbers, $\bar{Z}_m(X)\to0$ almost surely as $m\to\infty$. Motivated by the central limit theorem (CLT), $\tilde{Z}_m(X)=\sqrt{m}\bar{Z}_m(X)$ has a non-trivial limiting distribution as $m \to \infty$. We further denote $\sigma^2(X)=\Var(Z_j(X)|X)$. For notational simplicity, we write $L=L(X)$, $L_m=L_m(X)$, and $\tilde{Z}_m=\tilde{Z}_m(X)$, with the corresponding quantities at $X_i$ denoted by $L_i$, $L_{m,i}$ and $\tilde{Z}_{m,i}$. The following assumption imposes regularity conditions on the joint density of $(L,\tilde{Z}_m)$.

\begin{assumption}\label{ass:regular_condition}
	Let $f_{m}(\cdot,\cdot)$ denote the joint density of $L$ and $\tilde{Z}_m$. Suppose that $f_{m}(y,z)$ is thrice differentiable w.r.t.\ $y$ and that for $m\geq 1$, there exist nonnegative functions $p_{m,k}(\cdot)$, $k = 0,1,2,3$, such that for $k \in \{0,1,2,3\}$,
	\begin{align*}
		\left|\frac{\partial^{k}}{\partial y^{k}}f_{m}(y,z)\right| \leq p_{m,k}(z),
	\end{align*}
	for all $(y,z)$. In addition,
	\begin{align*}
		\sup_m\int_{\R}\left|z\right|^{r}p_{m,k}(z) dz < \infty,
	\end{align*}
	for $k \in \{0,1,2,3\}$ and $0\leq r\leq 4$.
\end{assumption}

Assumption \ref{ass:regular_condition} is the standard assumption in the nested simulation framework and similar assumptions have been used in a lot of related literature \citep[see, e.g.,][]{gordy2010,liang2024}.
For typical applications, it is easier to generate an outer-level sample than to generate an inner-level sample \citep[see, e.g.,][]{zhang2021}, and then the effort to generate an outer-level sample can be negligible. Therefore, we suppose the total budget $\Gamma = nm$ without loss of generality. A main problem of SNS lies in the budget allocation, i.e., given the total budget $\Gamma$, how to set $n$ and $m$ to minimize the mean squared error (MSE) of the SNS estimate. Under the regularity and moment conditions for the conventional nested estimator \citep{gordy2010}, researchers have proved that to minimize the MSE, the simulation budget should be allocated by $n = O(\Gamma^{2/3})$ and $m = O(\Gamma^{1/3})$. As a result, the optimal MSE of the SNS estimate is $O(n^{-1}) = O(\Gamma^{-2/3})$, which is significantly slower than the canonical rate $O(\Gamma^{-1})$ of Monte Carlo method.

The slow rate originates from the ingredient $\E[(L(X)-u)^+]$ in the definition of CVaR, and is because the closed form of $L(X)$ is unknown and must be estimated by the sample mean. It is easy to find that if $L(X)$ is analytical, i.e., we can obtain samples $L_1(X),...,L_{\Gamma}(X)$ (i.i.d. with $L(X)$), then using the sample average approximation (SAA) method gives the canonical rate \citep[see Theorem 5.7 in][]{shapiro2014}. However, estimating $L(X)$ requires $m = O(\Gamma^{1/3}) \to \infty$ inner-level samples and gives $L_{m,1} = m^{-1}\sum_{j=1}^{m}Y_{1j},...,L_{m,n} = m^{-1}\sum_{j=1}^{m}Y_{nj}$, where $n = O(\Gamma^{2/3})$, leading to the slow rate ($O(n^{-1}) = O(\Gamma^{-2/3})$).

\subsection{Methods for Rate Improvement}
In this paper, our objective is to enhance the rate of SNS method to the canonical convergence rate, i.e., from $O(\Gamma^{-2/3})$ to $O(\Gamma^{-1})$. To achieve this goal, we rely on two key components. For the first component, we focus on the ingredient $\E[(L(X)-u)^+]$ in \eqref{eq:population-objective} and try to construct an unbiased estimator for it with only finite (or finite in expectation) inner-level sample size. If this can be fulfilled, the MSE of the unbiased estimator is identical to its variance, whose order is of $O(1/n)$ with $n$ being the outer-level sample size. Moreover, using finite inner-level sample size implies $n$ has the same order with the total budget $\Gamma$. As a result, the above estimator achieve the canonical convergence rate while estimating  $\E[(L(X)-u)^+]$ for any given $u$.

For the second component, we extend the rate improvement from a fixed threshold $u$ to the optimization problem defining CVaR. Rather than viewing the estimation problems at different values of $u$ separately, we regard them collectively as the estimation and optimization of an objective function indexed by $u\in\mathcal{U}$. This change in viewpoint leads naturally to an {\it{empirical process}} indexed by the threshold $u$ and hence requires a stronger form of control over the entire threshold set $\mathcal{U}$. As a result, even if $\E[(L(X)-u)^+]$ may be estimated at the canonical Monte Carlo rate for every fixed $u\in\mathcal{U}$, this point-wise rate does not automatically carry over to the resulting CVaR estimator after optimization.

The main difficulty is that the threshold at which the objective function is evaluated is itself estimated from simulation samples. Estimation errors in the empirical objective function may affect both the estimated minimizer and the estimated optimal value. Moreover, if the same samples are used for threshold estimation and objective function evaluation, the dependence between these two steps may introduce additional bias and complicate the analysis of the resulting CVaR estimator.

\section{Unbiased Estimate of EEL}\label{sec:fixed-threshold}

Fix $u\in\mathcal U$ and write $\theta(u)=\E[(L(X)-u)^+]$. In this section, we construct an unbiased estimator for $\theta(u)$ with finite inner-level sample size in expectation. 

Note that $\E[|L_m - L|] = m^{-1/2}\E[|\tilde{Z}_m|] \leq m^{-1/2}(\E[\tilde{Z}_m^2])^{1/2} = m^{-1/2}(\E[\sigma^2(X)])^{1/2}$. Therefore, when $\E[\sigma^2(X)] < \infty$ (a common condition in nested simulation literature), $\E[|L_m - L|] \to 0$. Because the function $t\mapsto(t-u)^+$ is $1$-Lipschitz, $|\E[(L_m - u)^+] - \E[(L-u)^+]| \leq \E[|(L_m - u)^+ - (L-u)^+|] \leq \E[|L_m - L|] \to 0$, i.e., $\theta(u) = \lim_{m\to\infty}\E[(L_m - u)^+]$. Suppose that $m=m(\ell) \in \mathbb{N}^{+}$ is a monotonically increasing function of $\ell$ with $\lim_{\ell \to \infty}m(\ell) = \infty$, where $\mathbb{N}^{+} = \{1,2,...\}$, and let $\Delta^{\dagger}_{\ell}(u) = (L_{m(\ell)} - u)^+ - (L_{m(\ell-1)} - u)^+$ for $\ell \geq 1$. As a result, we can write 
\begin{align}\label{eq:sum_rep}
    \theta(u) = \E[(L_{m(0)} - u)^+] + \lim_{k\to\infty}\sum_{\ell=1}^{k}\E[\Delta^{\dagger}_{\ell}(u)].
\end{align}
The summation expression in \eqref{eq:sum_rep} implies a possible unbiased estimator of $\theta(u)$ with finite inner sample size in expectation. In particular, let $K$ be a positive integer-valued random variable, finite almost surely, with $\Pp(K = k) > 0$ for any $k \geq 1$ and let $K$ be independent of all outer- and inner-level random variables. Write $p_k=\Pp(K=k)$. For the dyadic sequence $m(\ell)=2^\ell$ used below, set
\begin{align*}
    Z^{\dagger}(u) = (L_{m(0)} - u)^+ + \frac{\Delta^{\dagger}_K(u)}{p_K}.
\end{align*}
Then we have
\begin{align*}
    \E[Z^{\dagger}(u)] &= \E[(L_{m(0)} - u)^+] + \E\left[\frac{\Delta^{\dagger}_K(u)}{p_K}\right] = \E[(L_{m(0)} - u)^+] + \E\left[\E\left[\frac{\Delta^{\dagger}_K(u)}{p_K} \Bigg| K\right]\right]\\
    &= \E[(L_{m(0)} - u)^+] + \E\left[\frac{\E[\Delta^{\dagger}_K(u)\mid K]}{p_K}\right] = \E[(L_{m(0)} - u)^+] + \lim_{k\to\infty}\sum_{\ell=1}^{k}\E[\Delta^{\dagger}_{\ell}(u)] = \theta(u),
\end{align*}
where absolute integrability follows from $\sum_{k\ge1}\E|\Delta_k^\dagger(u)|<\infty$ by the Lipschitz bound and the dyadic $L_1$ rate above.

To construct the final estimator for $\theta(u)$, two issues need to be addressed. The first is how to specify the distribution of $K$, and the second is how to choose the function $m(\ell)$. For the first issue, following \cite{chopin2025towards}, we consider a geometric distribution ${\mbox{Geometric}}(p)$ such that $p_k = (1-p)^{k-1}p$ for $k=1,2,...$, which yields a convenient form for the theoretical analysis. More importantly, its relatively heavy tail assigns non-negligible probability to large values of $K$. This feature is particularly desirable in portfolio risk management, where occasionally using large inner-level sample sizes is important for accurately capturing rare but consequential tail events.
For the second issue, following the standard construction in the multilevel Monte Carlo literature (MLMC) \citep[see, e.g.,][]{giles2018mlmc}, we set $m(\ell)=2^\ell$ and hence $m(\ell)=2m(\ell-1)$. Then, the $m(\ell)$ inner-level samples can be divided into two disjoint groups of equal size. Let $L_{m(\ell-1),1}$ and $L_{m(\ell-1),2}$ denote the sample averages based on the first and second halves of these $m(\ell)$ samples, respectively. To fully exploit all the samples, we adopt the {\it{antithetic approach}} commonly used in MLMC and define\footnote{Note that to construct $\Delta_\ell(u)$, we only generate $m(\ell)$ inner-level samples and each sample is used twice.}
\begin{equation}\label{eq:delta}
	\Delta_\ell(u)=(L_{m(\ell)}-u)^+-\frac{1}{2}(L_{m(\ell-1),1}-u)^+-\frac{1}{2}(L_{m(\ell-1),2}-u)^+.
\end{equation}
Since both $L_{m(\ell-1),1}$ and $L_{m(\ell-1),2}$ have the same distribution as $L_{m(\ell-1)}$, $\E[\Delta_\ell(u)]=\E[\Delta^{\dagger}_\ell(u)]$. In the following, we use $\Delta_\ell(u)$ instead of $\Delta^{\dagger}_\ell(u)$.

\begin{figure}[tb]
\centering

\resizebox{\linewidth}{!}{%
\begin{tikzpicture}[font=\small]

\node[sampling input] at (0,2.70)
  {$(X_1,K_1)$};

\node[sampling input] at (0,1.82)
  {$\vdots$};

\node[sampling input] (xi) at (0,0.80)
  {$(X_i,K_i)$};

\node[sampling input] at (0,-0.22)
  {$\vdots$};

\node[sampling input] at (0,-1.10)
  {$(X_n,K_n)$};

\node[sampling all] (samples) at (4.55,0.30) {};

\node[sampling half] (halfone) at (4.55,1.12)
  {$Y_{i,1},...,Y_{i,2^{K_i-1}}$};

\node[sampling half] (halftwo) at (4.55,-0.52)
  {$Y_{i,2^{K_i-1}+1},...,\;Y_{i,2^{K_i}}$};

\node[sampling statistic] (y0) at (9.15,3.05)
  {$Y_{i,0}$};

\node[sampling statistic] (ellone) at (9.15,1.35)
  {$L_{m(K_i-1),1}(X_i)$};

\node[sampling statistic] (ellfull) at (9.15,0)
  {$L_{m(K_i)}(X_i)$};

\node[sampling statistic] (elltwo) at (9.15,-1.35)
  {$L_{m(K_i-1),2}(X_i)$};

\coordinate (fork) at (1.60,0.80);

\draw
  (xi.east) -- (fork);

\draw[->]
  (fork) |- (samples.west);

\draw[->]
  (fork) |- (y0.west);

\draw[->]
  (halfone.east) -- (ellone.west);

\draw[->]
  (samples.east) -- (ellfull.west);

\draw[->]
  (halftwo.east) -- (elltwo.west);

\node[sampling result] (z) at (13.15,0.65)
  {$Z_i(u)$};

\draw[->]
  (y0.east) -- (z.135);

\draw[->]
  (ellone.east) -- (z.165);

\draw[->]
  (ellfull.east) -- (z.195);

\draw[->]
  (elltwo.east) -- (z.225);

\end{tikzpicture}%
}

\caption{Illustration of the sampling procedure for the proposed estimator.}
\label{fig:estimator-sampling}
\end{figure}
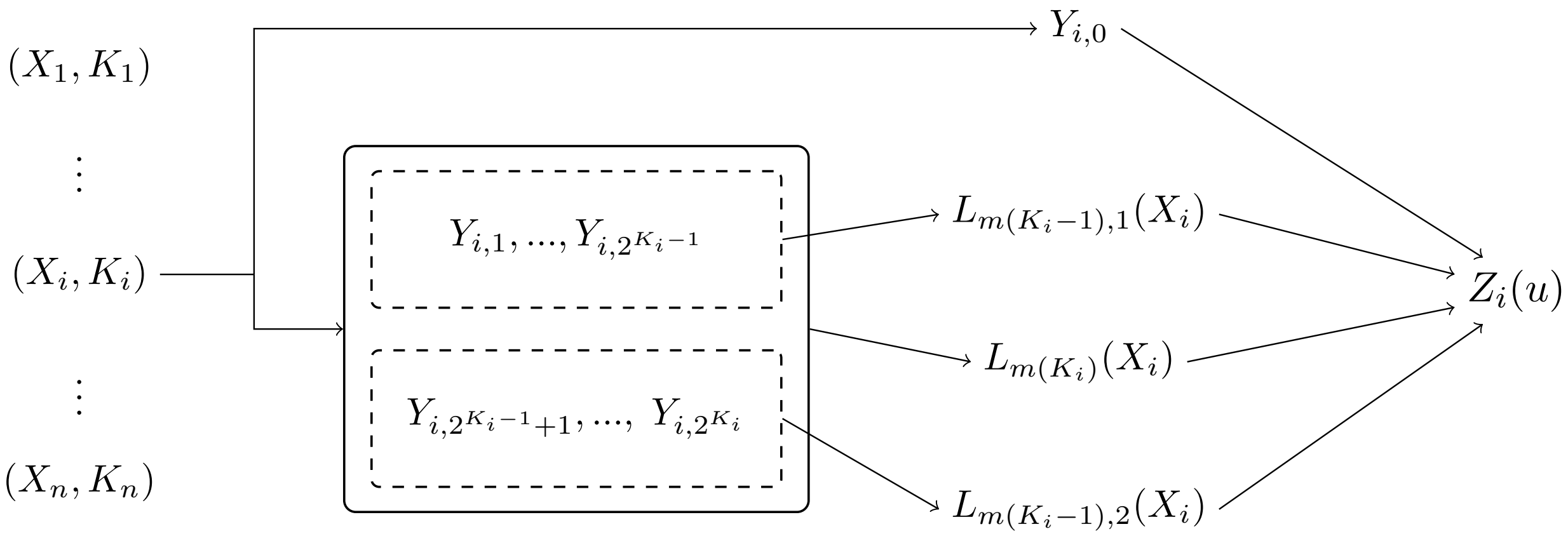

The estimator of $\theta(u)$ is constructed as follows (see Figure \ref{fig:estimator-sampling}). In the outer level, we generate $n$ i.i.d. sample pairs $\{(X_i, K_i): i=1,...,n\}$. In the inner level, given a outer-level sample pair $(X_i,K_i)$, we generate $m(K_i) = 1 + 2^{K_i}$ inner-level samples $\{Y_{ij}: j=0,1,...,2^{K_i}\}$. Then, $(L(X_i) - u)^+$ is estimated by 
\begin{equation}\label{eq:Z}
    Z_i(u) = (Y_{i0} - u)^+ + \frac{\Delta_{K_i}(u)}{p_{K_i}},
\end{equation}
where $\Delta_{K_i}(u) = (L_{m(K_i)}(X_i)-u)^+-2^{-1}(L_{m(K_i-1),1}(X_i)-u)^+-2^{-1}(L_{m(K_i-1),2}(X_i)-u)^+$ with $L_{m(K_i)}(X_i) = 2^{-K_i}\sum_{j=1}^{2^{K_i}}Y_{ij}$, $L_{m(K_i-1),1}(X_i) = 2^{-(K_i-1)}\sum_{j=1}^{2^{K_i - 1}}Y_{ij}$ and $L_{m(K_i-1),2}(X_i) = 2^{-(K_i-1)}\sum_{j=2^{K_i - 1} + 1}^{2^{K_i}}Y_{ij}$. In the end, $\theta(u)$ can be estimated by $\hat{\theta}_n(u) = n^{-1}\sum_{i=1}^{n}Z_i(u)$.

\begin{proposition}\label{prop:fixed-threshold}
Suppose that $\E[Y^4] < \infty$, $K \sim {\mbox{Geometric}}(1 - 2^{-\gamma})$ with $1<\gamma<3/2$ and Assumption \ref{ass:regular_condition} holds. Then the expected inner-level sample size is finite and $\E[(\hat{\theta}_n(u) - \theta(u))^2] = O(n^{-1})$.
\end{proposition}

The proof of Proposition \ref{prop:fixed-threshold} is provided in Appendix \ref{app:fixed-threshold-proof}. It follows from Proposition \ref{prop:fixed-threshold} that the MSE (or variance) of the proposed unbiased estimator is $O(n^{-1})$, where $n$ is the number of the outer-level sample size. Furthermore, for each outer-level sample, the expected inner-level sample size is finite, meaning that $n$ has the same order as the total budget $\Gamma$. As a consequence, the MSE of the proposed estimator converges with the canonical rate $O(\Gamma^{-1})$.

\begin{remark}
Although $\Delta_k(u)$ and $\Delta_k^\dagger(u)$ have the same expectation, their second moments generally decay at different rates. To see this, write $A_k=L_{2^{k-1},1}$, $B_k=L_{2^{k-1},2}$, and $C_k=(A_k+B_k)/2$. Under the nested coupling used above,
\begin{equation*}
\Delta_k^\dagger(u)=\Delta_k(u)+\frac{(B_k-u)^+-(A_k-u)^+}{2}.
\end{equation*}
The first term is symmetric in $(A_k,B_k)$, whereas the second is antisymmetric. Since $A_k$ and $B_k$ are conditionally i.i.d.\ given $X$, the cross term has expectation zero, and hence
\begin{equation*}
\mathbb E[(\Delta_k^\dagger(u))^2]=\mathbb E[\Delta_k(u)^2]+\frac{1}{2}\mathbb E\!\left[\operatorname{Var}((A_k-u)^+\mid X)\right].
\end{equation*}
When $\mathbb E[\sigma^2(X)\mathbf 1\{L>u\}]>0$, the additional term is of order $2^{-k}$. Indeed, away from the threshold, the hockey-stick function is locally linear on $\{L>u\}$ and locally constant on $\{L<u\}$. For $m=2^{k-1}$, the conditional CLT and the Lipschitz bound give $m\Var((A_k-u)^+\mid X)\to\sigma^2(X)\mathbf1_{\{L>u\}}$ almost surely: when $L\ne u$, the rescaled hinge difference from $(L-u)^+$ equals its linearization with probability tending to one, and its squared deviation from $(L-u)^+$ after scaling by $m$ is uniformly integrable conditional on $X$ by the conditional fourth-moment formula for sample means. Also $m\Var((A_k-u)^+\mid X)\le\sigma^2(X)$ by comparison with $(L-u)^+$. Dominated convergence and the antithetic second-moment bound give
\begin{equation*}
\lim_{k\to\infty}2^k\mathbb E[(\Delta_k^\dagger(u))^2]=\mathbb E[\sigma^2(X)\mathbf 1\{L>u\}]>0.
\end{equation*}
In contrast, $\Delta_k(u)$ vanishes whenever $A_k$ and $B_k$ lie on the same side of $u$, leading to the faster bound $\mathbb E[\Delta_k(u)^2]=O(2^{-3k/2})$ established in Appendix~\ref{app:fixed-threshold-proof}.

This distinction is essential for randomization. Write $p_k=\mathbb P(K=k)$. Finite expected simulation work requires $\sum_{k\geq1}2^kp_k<\infty$, whereas a finite second moment of the randomized correction requires $\sum_{k\geq1}\mathbb E[(\Delta_k^\dagger(u))^2]/p_k<\infty$. For $p_k\asymp2^{-\gamma k}$, these conditions require $\gamma>1$ and $\gamma<1$, respectively, and therefore cannot hold simultaneously. More generally, Cauchy--Schwarz rules out their simultaneous finiteness because $\sqrt{2^k\mathbb E[(\Delta_k^\dagger(u))^2]}\asymp1$. Thus, replacing $\Delta_k$ by $\Delta_k^\dagger$ preserves the telescoping expectation but generally destroys the finite-work, finite-variance property needed for the canonical Monte Carlo rate.
\end{remark}

\section{The Proposed Estimator}
\subsection{Naive Estimator}\label{sec:naive}
According to the sampling procedure of the unbiased estimator (see Figure \ref{fig:estimator-sampling}), all of the outer- and inner-level samples are not related to $u$. In other words, the generated samples can be used for constructing unbiased estimators of $\E[(L(X) - u)^+]$ with $u \in \mathcal{U}$, i.e., we obtain an estimating function for $u + (1-\alpha)^{-1}\E[(L(X) - u)^+]$, denoted by $u + (1-\alpha)^{-1}\hat{\theta}_n(u)$. Therefore, a naive estimator for CVaR is 
\begin{align*}
    \hat{v}_{n}^{naive} = \min_{u \in \mathcal{U}}\{u + (1 - \alpha)^{-1}\hat{\theta}_n(u)\}.
\end{align*}

\begin{remark}
After the inner averages have been computed, $\Phi_n$ is piecewise affine with at most four knots per outer-level sample. Sort the knots in $\mathcal U$ and sweep from the left endpoint, updating the slope at tied knots together. Comparing the values at both endpoints and all knots gives the smallest minimizer in $O(n\log n)$ operations.
\end{remark}

To analyze the properties of the naive estimator $\hat{v}_{n}^{naive}$, we denote by $\Phi(u) = u + (1-\alpha)^{-1}\E[(L(X) - u)^+]$, $\Phi_n(u) = u + (1-\alpha)^{-1}\hat{\theta}_n(u)$ and $U_{n} = \argmin_{u\in \mathcal{U}}\{\Phi_n(u)\}$. Note that $\Phi_n(u)$ is a linear combination of lots of hockey-stick functions, meaning that $\Phi_n(\cdot)$ is a continuous function on the compact set $\mathcal{U}$. Therefore, $U_n = \argmin_{u\in \mathcal{U}}\{\Phi_n(u)\} = \{u\in \mathcal{U}: \Phi_n(u) = \hat{v}_{n}^{naive}\}$ is a non-empty compact set. Without loss of generality, we denote by $\hat{u}_n^{naive} = \min\{U_n\}$. In the following, we consider the error of the naive estimator $\hat{v}_n^{naive} = \Phi_n(\hat{u}_n^{naive})$ and before that, we present the following assumption to ensure that the $\alpha$-quantile of $L(X)$ is unique.

\begin{assumption}\label{ass:identification}
The conditional expectation $L(X)$ has a positive and continuous density in a neighborhood of $u_{\alpha}$.
\end{assumption}

Assumption \ref{ass:identification} is the standard assumption in nested simulation for risk measurement and has been considered by \cite{zhang2021}. Under Assumption \ref{ass:identification}, the $\alpha$-quantile of $L(X)$ is unique. According to the Taylor's expansion, at a neighborhood of $u_\alpha$,
\begin{align}\label{eq:asympt_Phi}
	\Phi(u)-\Phi(u_\alpha) =& \Phi'(u_\alpha) (u-u_\alpha) + \frac{\Phi''(u_\alpha)}{2} (u-u_\alpha)^2 + o((u-u_\alpha)^2)\nonumber\\
	=& \frac{f_L(u_\alpha)}{2(1-\alpha)}(u-u_\alpha)^2+o((u-u_\alpha)^2),
\end{align}
where $f_L(\cdot)$ is the density function of $L(X)$ and the second equality is due to $\Phi'(u_\alpha) = 0$ and $\Phi''(u_\alpha) = (1-\alpha)^{-1}f_L(u_\alpha)$.

Note that
\begin{align}\label{eq:error_decomp}
	\hat{v}_n^{naive} - v_\alpha =& \Phi_n(\hat{u}_n^{naive}) - \Phi(\hat{u}_n^{naive}) + \Phi(\hat{u}_n^{naive}) - \Phi(u_\alpha)\nonumber\\
    =& \underbrace{\Phi_n(u_\alpha) - \Phi(u_\alpha)}_{{\mbox{Term I}}} + \underbrace{\Phi_n(\hat{u}_n^{naive}) - \Phi(\hat{u}_n^{naive}) - (\Phi_n(u_\alpha) - \Phi(u_\alpha))}_{{\mbox{Term II}}} + \underbrace{\Phi(\hat{u}_n^{naive}) - \Phi(u_\alpha)}_{\mbox{Term III}}.
\end{align}
In the following, we consider Terms I$\sim$III separately and analyze the properties of the naive estimator $\hat{v}_n^{naive}$.
Firstly, according to the definitions of $\Phi_n$ and $\Phi$, $\Phi_n(u_\alpha) - \Phi(u_\alpha) = (1 - \alpha)^{-1}(\hat{\theta}_n(u_\alpha) - \theta(u_\alpha))$. Then it follows from Proposition \ref{prop:fixed-threshold} that Term 1 satisfies that $\E[(\Phi_n(u_\alpha) - \Phi(u_\alpha))^2] = (1 - \alpha)^{-2} \E[(\hat{\theta}_n(u_\alpha) - \theta(u_\alpha))^2] = O(n^{-1})$.

Secondly, we study Term II of \eqref{eq:error_decomp}, which is related to $\Phi_n(\hat{u}_n^{naive}) - \Phi(\hat{u}_n^{naive})$ and Term I. Note that $\Phi_n(\hat{u}_n^{naive}) - \Phi(\hat{u}_n^{naive}) \leq \Phi_n(u_\alpha) - \Phi(\hat{u}_n^{naive}) \leq \Phi_n(u_\alpha) - \Phi(u_\alpha)$. Therefore, $\E[\Phi_n(\hat{u}_n^{naive}) - \Phi(\hat{u}_n^{naive})] \leq \E[\Phi_n(u_\alpha) - \Phi(u_\alpha)] = 0$, and this phenomenon is called {\it{optimizer's curse}} \citep{smith2006optimizer}. The reason is that $\Phi_n(\cdot)$ is defined by the samples $\{(X_i, Y_{ij}, i=1,...,n, j = 0,1,...,2^{K_i}\}$ while $\hat{u}^{naive}$ is obtained by the same samples. As a result, $\Phi_n(\hat{u}_n^{naive})$ may have a negative bias. Furthermore, we provide the following proposition which implies that the second-order moment of $\Phi_n(\hat{u}_n^{naive}) - \Phi(\hat{u}_n^{naive})$ is unbounded.

\begin{proposition}\label{prop:infinite-mse}
Suppose that the conditions of Proposition~\ref{prop:fixed-threshold} and Assumption~\ref{ass:identification} hold. Then, for every integer $n\geq 1$, $\E\bigl[(\mathrm{Term~II})^2\bigr]=\infty$.
\end{proposition}

The proof of Proposition \ref{prop:infinite-mse} is provided in Appendix \ref{app:failure}. This proposition reveals that the issue with Term II is more fundamental than its negative bias. The problem arises because the threshold is selected using the same samples that are used to evaluate the objective.  Such data-dependent selection allows the optimization procedure to exploit unusually favorable simulation noise, especially from rare large values of the random level $K$, leading to extreme underestimation of the objective. This phenomenon can be viewed as an instance of the optimizer's curse: minimizing a noisy objective tends to select realizations with unusually negative estimation errors. Although the randomized estimator has finite variance for any fixed threshold, this variance property does not extend to the optimized objective.

Thirdly, we consider Term III of \eqref{eq:error_decomp}. According to Assumption \ref{ass:identification} and \eqref{eq:asympt_Phi}, Term III is equal to $O((\hat{u}_n^{naive} - u_\alpha)^2)$. Because the feasible region $\mathcal{U}$ is a compact set, the second-order moment of Term III is bounded. However, to ensure that the second-order moment converges to 0 with rate $o(n^{-1})$, we should prove that $\E[(\hat{u}_n^{naive} - u_\alpha)^4] = o(n^{-1})$. Equivalently, we should prove that $n^{1/4} (\hat{u}_n^{naive} - u_\alpha)$ converges to 0 in probability and $\{n(\hat{u}_n^{naive} - u_\alpha)^4\}$ is uniformly integrable. The following proposition establishes that the first argument hold while the second argument does not hold.

\begin{proposition}\label{prop:naive-probability}
Under the conditions of Proposition~\ref{prop:infinite-mse}, $\hat u_n^{naive}-u_\alpha=\Op(n^{-1/(1+2\gamma)})$. Nevertheless, there are constants $c>0$ and $n_0$ such that for $n \geq n_0$
\begin{equation}\label{eq:threshold-moment-lower}
\E[|\hat u_n^{naive}-u_\alpha|^4]
\geq c n^{-1/(2\gamma-1)}.
\end{equation}
\end{proposition}

The proof of Proposition \ref{prop:naive-probability} is provided in Appendix \ref{app:naive-weak-proof}. Since $1<\gamma<3/2$, we have $1/(1+2\gamma)>1/4$, meaning that $n^{1/4}(\hat u_n^{naive}-u_\alpha)$ converges to zero in probability. However, the fourth-moment lower bound in \eqref{eq:threshold-moment-lower} gives $n\E[|\hat u_n^{naive}-u_\alpha|^4]\to\infty$, because $1/(2\gamma-1)<1$. Therefore, the uniform integrability required above does not hold. In particular, Term III has a finite second moment for every $n$, but this second moment does not converge to zero at rate $o(n^{-1})$.

\subsection{Our Estimator}\label{sec:median}\label{sec:repair}
According to the analysis of Terms I$\sim$III in \eqref{eq:error_decomp}, two issues need to be addressed to obtain the canonical MSE rate for CVaR estimation. For Term II, Proposition \ref{prop:infinite-mse} shows that using the same samples to estimate $u_\alpha$ and evaluate the objective in \eqref{eq:population-objective} can lead to an infinite second moment. Therefore, the samples used for these two purposes should be separated. For Term III, Proposition \ref{prop:naive-probability} gives a convergence rate in probability for $\hat{u}_n^{naive} - u_\alpha$, but its fourth moment does not converge to zero at the canonical rate. Therefore, we also need to modify the estimator of $u_\alpha$. In the following, we address these two issues one by one.

To address the first issue, let the total outer-level sample size be $n=2s$ and generate the samples according to the procedure shown in Figure~\ref{fig:estimator-sampling}. Then, we partition the outer-level sample indices $\{1,...,n\}$ into two sets, denoted by $I_1$ and $I_2$, respectively. Without loss of generality, we take $I_1=\{1,...,s\}$ and $I_2=\{s+1,...,2s\}$. For $\ell=1,2$, fold $\ell$ consists of the outer-level samples indexed by $I_\ell$ and their associated inner-level samples. Write $I_{-1}=I_2$ and $I_{-2}=I_1$. For each $\ell=1,2$, the outer-level samples indexed by $I_{-\ell}$ and the associated inner-level samples are used to estimate $u_\alpha$, whereas those indexed by $I_\ell$ are used to evaluate the objective at the resulting estimate of $u_\alpha$. Since the two folds are independent, the estimator of $u_\alpha$ is independent of the samples used for objective evaluation, which avoids the problem of optimizer's curse.

\begin{remark}
The above method is referred to as cross-fitting and has been employed in other areas, such as double machine learning (DML) \citep{chernozhukov2018}. In fact, estimating CVaR in our setting can be viewed as a scenario similar to applications of DML. Specifically, $u_\alpha$ is the nuisance parameter and $v_\alpha$ is the objective parameter. To estimate $v_\alpha$, we must estimate $u_\alpha$ at first. If the samples used to estimate $u_\alpha$ and $v_\alpha$ are not split, the final estimator will be biased. However, our method differs from DML in two respects. First, while DML typically uses machine learning methods to estimate potentially high-dimensional nuisance parameters, we estimate the scalar nuisance parameter $u_\alpha$ through stochastic optimization. Second, DML typically requires the construction of a Neyman-orthogonal score to reduce the effect of nuisance parameter estimation errors. In our setting, this orthogonality property follows naturally from the first-order optimality condition of the CVaR formulation (i.e., $\Phi'(u_\alpha) = 0$).
\end{remark}

\begin{remark}
Our cross-fitting method also differs from the jackknife-based FAST method proposed by \cite{liang2024}. The FAST method partitions the inner-level samples associated with each outer-level sample into several groups and combines estimators with different inner sample sizes to cancel leading bias terms caused by finite inner sampling. In contrast, we partition the independent outer-level samples into two folds, with all inner-level samples associated with each outer-level sample assigned to the same fold.
\end{remark}

Secondly, we consider the construction of an estimator of $u_\alpha$ using the samples indexed by $I_{-\ell}$. Choose an odd integer $1\leq q_s\leq s$ satisfying $q_s\sim c_q\log s$ for a fixed constant $c_q>0$, and let $b_s=\lfloor s/q_s\rfloor$. We partition the first $q_sb_s$ indices in $I_{-\ell}$ into $q_s$ disjoint sets $\mathcal I_{-\ell,1},...,\mathcal I_{-\ell,q_s}$, each containing $b_s$ indices. For each $j=1,...,q_s$, applying the naive estimator to the samples indexed by $\mathcal I_{-\ell,j}$ gives
\begin{equation}\label{eq:block-selector}
    \hat u_{-\ell,j}=\min\left\{\argmin_{u\in\mathcal U}\left[u+\frac{1}{(1-\alpha)b_s}\sum_{i\in\mathcal I_{-\ell,j}}Z_i(u)\right]\right\}.
\end{equation}
As in the definition of $\hat u_n^{naive}$, the smallest minimizer is selected if there are multiple minimizers. Define the final estimator of $u_\alpha$ as the median of these blockwise estimates, i.e., 
\begin{equation}\label{eq:median-selector}
    \tilde u_{-\ell}=\operatorname{median}\{\hat u_{-\ell,1},...,\hat u_{-\ell,q_s}\}.
\end{equation}
The remaining $s-q_sb_s\leq q_s-1$ samples are not used to construct $\tilde u_{-\ell}$. However, all $s$ outer-level samples indexed by $I_{-\ell}$ and associated inner-level samples are retained for objective evaluation at the estimate of $u_\alpha$ constructed from the samples indexed by $I_\ell$.

The use of the median is motivated by Proposition~\ref{prop:naive-probability}. It follows from Proposition \ref{prop:naive-probability} that for any $\rho\in(0,1/2)$, there exists a constant $A_\rho>0$ such that $\Pp\left(|\hat u_{-\ell,j}-u_\alpha|>A_\rho b_s^{-1/(1+2\gamma)}\right)\leq\rho$ for every $j=1,...,q_s$ and all sufficiently large $s$. The median can lie outside this neighborhood only if at least $(q_s+1)/2$ of the independent blockwise estimates lie outside it. A binomial tail bound therefore gives
\begin{equation*}
    \mathbb{P}\left(|\tilde u_{-\ell}-u_\alpha|>A_\rho b_s^{-1/(1+2\gamma)}\right)\leq (4\rho(1-\rho))^{q_s/2}.
\end{equation*}
For any fixed $c_q>0$, a sufficiently small fixed $\rho$ makes this bound $o(s^{-4/(1+2\gamma)})$. In other words, median aggregation provides tail control that makes the contribution of rare, large estimation errors asymptotically negligible after normalization. Together with the boundedness of $\mathcal U$, this tail bound ensures uniform integrability of the normalized fourth powers $b_s^{4/(1+2\gamma)}|\tilde u_{-\ell}-u_\alpha|^4$. Since $b_s\asymp s/\log s$, it follows that
\begin{equation*}
    \mathbb{E}[|\tilde u_{-\ell}-u_\alpha|^4] =O\left(\left(\frac{\log s}{s}\right)^{4/(1+2\gamma)}\right)=o(s^{-1}),
\end{equation*}
where the last relation follows from $\gamma<3/2$. The detailed argument is provided in Appendix~\ref{app:regular-rate-proof}. Together with \eqref{eq:asympt_Phi}, this fourth-moment bound provides the required control of the second moment of Term~III.

Next, for each $\ell=1,2$, using the samples indexed by $I_\ell$ to evaluate the objective at $\tilde u_{-\ell}$ ($\tilde u_{-\ell}$ is defined as the estimate of $u_\alpha$ constructed from $I_{-\ell}$) gives
\begin{equation}\label{eq:fold-value}
    \tilde V_\ell = \tilde u_{-\ell} + \frac{1}{(1-\alpha)s}\sum_{i\in I_\ell}Z_i(\tilde u_{-\ell}).
\end{equation}
Finally, averaging the two resulting estimates gives the proposed estimator of $v_\alpha$.
\begin{equation}\label{eq:robust-crossfit}
    \tilde v_n=\frac12(\tilde V_1+\tilde V_2).
\end{equation}
Thus, each fold is used once to estimate $u_\alpha$ and once to evaluate the objective at the estimate obtained from the other fold. The whole procedure is shown in Algorithm \ref{alg:regular-cvar}.

\begin{algorithm2e}[t]
\caption{The proposed CVaR estimator}
\label{alg:regular-cvar}

\KwIn{Outer-level sample size $n=2s$, odd integer $1\leq q_s\leq s$.}
\KwOut{The estimate $\tilde v_n$ of $v_\alpha$.}

Generate $n$ independent outer-level samples and their associated inner-level samples according to Figure~\ref{fig:estimator-sampling}\;

Divide the samples into two folds with index sets $I_1=\{1,...,s\}$ and $I_2=\{s+1,...,2s\}$\;

Set $I_{-1}=I_2$, $I_{-2}=I_1$, and $b_s=\lfloor s/q_s\rfloor$\;

\For{$\ell=1,2$}{
    Partition the first $q_sb_s$ indices in $I_{-\ell}$ into $q_s$ disjoint sets $\mathcal I_{-\ell,1},...,\mathcal I_{-\ell,q_s}$, each containing $b_s$ indices\;

    Compute the blockwise estimates $\hat u_{-\ell,j}$, $j=1,...,q_s$, according to \eqref{eq:block-selector}\;

    Take their median to obtain $\tilde u_{-\ell}$, as in \eqref{eq:median-selector}\;

    Using all $s$ samples indexed by $I_\ell$, evaluate the objective at $\tilde u_{-\ell}$ to obtain $\tilde V_\ell$ according to \eqref{eq:fold-value}\;
}

Set $\tilde v_n=\frac12(\tilde V_1+\tilde V_2)$, as in \eqref{eq:robust-crossfit}\;

\end{algorithm2e}

In the following, we first provide the MSE of the proposed estimator and then consider its asymptotic distribution and the construction of CIs. For notational simplicity, set $a_\gamma=4/(1+2\gamma)$ and let $\kappa_\gamma=\E[1+2^K]$ denote the expected inner-level sample size for one outer-level sample pair $(X,K)$. When $\gamma \in (1,3/2)$, $a_{\gamma} > 1$ and Proposition \ref{prop:fixed-threshold} shows that $\kappa_\gamma<\infty$. Write $c_\alpha=(1-\alpha)^{-1}$, $H_i(u)=u+c_\alpha Z_i(u)$, $\psi_i=H_i(u_\alpha)-v_\alpha$, and $\sigma_\alpha^2=\Var(\psi_i)$.

\begin{theorem}\label{thm:main}
Suppose the conditions of Proposition~\ref{prop:fixed-threshold} and Assumption~\ref{ass:identification} hold and $q_s\sim c_q\log s$ with $c_q>0$. For even $n\to\infty$, the estimator in \eqref{eq:robust-crossfit} satisfies
\begin{equation}\label{eq:l2-linearization}
\tilde v_n-v_\alpha=\frac1n\sum_{i=1}^n\psi_i+R_n,\quad \E[R_n^2] = O\left(\left(\frac{\log n}{n}\right)^{a_\gamma}\right).
\end{equation}
\end{theorem}

The proof of Theorem \ref{thm:main} is provided in Appendix \ref{app:regular-rate-proof}. It follows from \eqref{eq:l2-linearization} that the leading term is $n^{-1}\sum_{i=1}^n\psi_i$, which is the same sample average obtained by evaluating the objective at the true threshold $u_\alpha$. Moreover, since $a_\gamma>1$, the second moment of the remainder is $o(n^{-1})$. Therefore, estimating the threshold does not change the leading term of the MSE. This differs from the probability rate for the naive threshold in Proposition \ref{prop:naive-probability}, because the remainder is now controlled in mean square rather than only in probability. In particular, $\kappa_\gamma$ is finite and does not depend on $n$, so $n$ has the same order as the expected simulation budget $\Gamma_n$. As a consequence, the MSE of the proposed estimator converges with the canonical rate $O(\Gamma_n^{-1})$. Here, $\Gamma_n$ is an expected budget, not a fixed limit at which a sampled level is truncated.

In the following, we provide the central limit theorem and confidence interval. Define $\bar Z_\ell=s^{-1}\sum_{i\in I_\ell}Z_i(\tilde u_{-\ell})$ and for $n \geq 4$, define
\begin{equation*}
\hat\sigma_n^2=\frac{c_\alpha^2}{n-2}\sum_{\ell=1}^2\sum_{i\in I_\ell}\{Z_i(\tilde u_{-\ell})-\bar Z_\ell\}^2.
\end{equation*}
Then, we have the following theorem, whose proof is provided in Appendix~\ref{app:variance-proof}.
\begin{theorem}\label{thm:inference}
Under the conditions of Theorem~\ref{thm:main},
\begin{equation}\label{eq:crossfit-clt}
\sqrt n(\tilde v_n-v_\alpha)\Rightarrow N(0,\sigma_\alpha^2),\quad \hat\sigma_n^2\longrightarrow\sigma_\alpha^2\quad\text{in probability}.
\end{equation}
If $\sigma_\alpha^2>0$, an asymptotically valid confidence interval of level $1-\eta$ is
\begin{equation*}
\left[\tilde v_n-z_{1-\eta/2}\frac{\hat\sigma_n}{\sqrt n},\;
\tilde v_n+z_{1-\eta/2}\frac{\hat\sigma_n}{\sqrt n}\right],
\end{equation*}
where $z_{1-\eta/2}$ is the corresponding standard normal quantile.
\end{theorem}

\begin{figure}[htbp]
\centering
\includegraphics[width=0.96\textwidth]{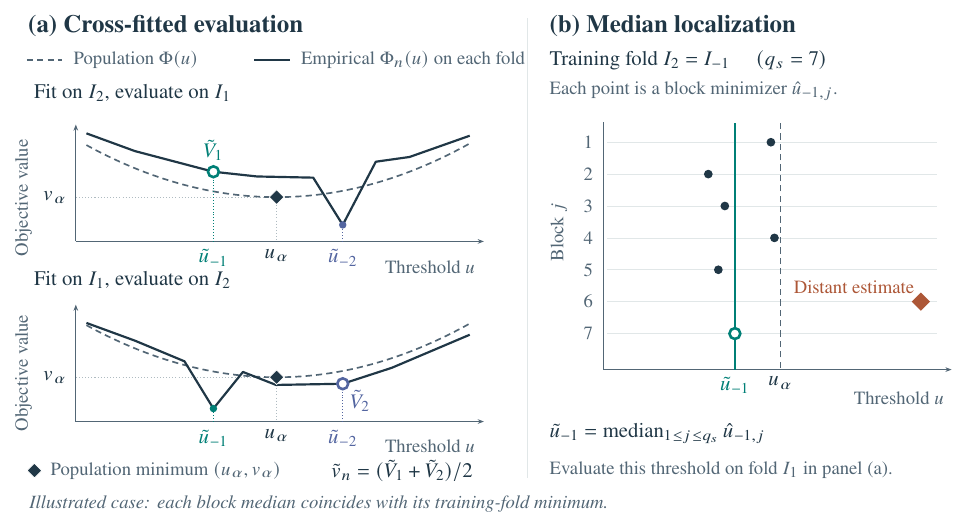}
\caption{The two safeguards in the regular-rate estimator. Median aggregation converts blockwise probability localization into fourth-moment control of the selected threshold. Cross-fitting then evaluates each median threshold on the opposite fold, preventing the selected threshold from aligning with an evaluation-fold notch.}
\label{fig:crossfit}
\end{figure}

Figure~\ref{fig:crossfit} illustrates the two components of the construction. The left panel depicts the two cross-fitting directions: in each direction, the threshold is estimated on one fold and evaluated on the other, thereby ensuring independence between threshold selection and value evaluation. The right panel shows how median aggregation remains stable when a minority of the blockwise threshold estimators are poorly localized.

\section{Choosing the Randomization Law and Reducing Variance}\label{sec:additional}

\subsection{Choosing the Randomization Exponent $\gamma$}

Every $\gamma\in(1,3/2)$ yields the $O(\Gamma_n^{-1})$ MSE established in Theorem~\ref{thm:main}. The choice of $\gamma$ nevertheless matters at a given simulation budget. A smaller $\gamma$ draws large levels more often, so each outer scenario requires more inner samples on average. A larger $\gamma$ allows us to generate more outer scenarios, but assigns a larger weight to a high-level correction whenever it is drawn. We therefore compare choices of $\gamma$ at the same expected simulation budget.

Let $p_{\gamma,k}=(1-2^{-\gamma})2^{-\gamma(k-1)}$ and $\kappa_\gamma=\E[1+2^K]$. At expected budget $\Gamma_n=n\kappa_\gamma$, Theorem~\ref{thm:main} gives
\begin{align*}
	\E[(\tilde v_n-v_\alpha)^2] = \frac{\sigma_\alpha^2(\gamma)}{n}+o(n^{-1}) = \frac{\kappa_\gamma\sigma_\alpha^2(\gamma)}{\Gamma_n} + o(\Gamma_n^{-1}).
\end{align*}
The quantity to minimize is the product of the expected work per scenario and its variance contribution. Following the work-variance criterion of \citet{rhee2015}, we define the oracle choice on a compact interval $\mathcal G=[1+\varepsilon,3/2-\varepsilon]$, where $0<\varepsilon<1/4$, by
\begin{equation}\label{eq:oracle-gamma}
    \gamma^*\in\argmin_{\gamma\in\mathcal G}\kappa_\gamma\sigma_\alpha^2(\gamma).
\end{equation}

To see how the two factors depend on $\gamma$, consider a single level $k$. Its contribution to expected work is $2^kp_{\gamma,k}$. Its contribution to the second moment of the randomized correction is $a_k(u_\alpha)/p_{\gamma,k}$, where $a_k(u)=\E[\Delta_k(u)^2]$. Indeed, conditioning on $K$ in \eqref{eq:Z} gives
\begin{equation}\label{eq:sigma-gamma}
    \sigma_\alpha^2(\gamma) =\frac{1}{(1-\alpha)^2}\left\{c(u_\alpha)+\sum_{k\ge1}\frac{a_k(u_\alpha)}{p_{\gamma,k}}\right\}.
\end{equation}
Here $c(u)$ collects the terms that are independent of $\gamma$. Specifically, writing $G(u)=(Y^{(0)}-u)^+$, we have $c(u)=\E[G(u)^2]+2\sum_{k\ge1}\E[G(u)\Delta_k(u)]-\theta(u)^2$. As $\gamma$ decreases to $1$, the expected work diverges. As $\gamma$ increases to $3/2$, the variance diverges because $a_k(u_\alpha)\asymp2^{-3k/2}$ under our assumptions (see Appendix~\ref{app:fixed-threshold-proof}).

This calculation suggests a simple default. For the level contributions, Cauchy-Schwarz gives
\begin{align*}
	\left(\sum_{k\ge1}2^kp_k\right)\left(\sum_{k\ge1}\frac{a_k(u_\alpha)}{p_k}\right)\geq \left(\sum_{k\ge1}\sqrt{2^k a_k(u_\alpha)}\right)^2.
\end{align*}
Equality gives the square-root allocation $p_k\propto\sqrt{a_k(u_\alpha)/2^k}$. Since the level cost grows as $2^k$ and the level second moment decays as $2^{-3k/2}$, this allocation has tail $p_k\asymp2^{-5k/4}$. We therefore use $\gamma=5/4$ in the numerical experiments. With this choice, one outer scenario requires $\kappa_{5/4}\approx8.3$ inner responses on average, independently of the total budget.

The choice $\gamma=5/4$ matches the decay of the square-root allocation at large $k$. In the geometric family, however, a single exponent $\gamma$ determines how often \emph{every} level is sampled. Two portfolios can have the same tail decay $a_k(u_\alpha)\asymp 2^{-3k/2}$ but quite different second moments at the first few levels. They can therefore have different minimizers of \eqref{eq:oracle-gamma}. The base response also enters this comparison. Even though its contribution to \eqref{eq:sigma-gamma} is independent of $\gamma$, the number of outer scenarios affordable at a fixed budget depends on $\kappa_\gamma$. Thus $\gamma = 5/4$ gives a theoretically motivated default. For portfolio-specific tuning, an independent pilot can estimate $\kappa_\gamma\Var[Z(u)]$ at a common preliminary VaR estimate $u$ for each candidate $\gamma$, and the candidate with the smallest estimated product can be used in the production run.

\subsection{Variance Reduction in Portfolio Risk Management}

In a portfolio application, a single inner response $Y$ is obtained by simulating a continuation of the market path conditional on the horizon state $X$. This gives us a second way to improve efficiency. We can change how the continuation paths are generated while preserving the conditional mean loss $L(X)$. To see where such a change can help, recall that the telescoping construction also holds conditional on $X$, so that $\E[Z(u)|X]=(L(X)-u)^+$. Consequently,
\begin{align*}
	\Var[Z(u_\alpha)]=\Var\left[(L(X)-u_\alpha)^+\right]+\E\left[\Var\left(Z(u_\alpha)|X\right)\right].
\end{align*}
The first term is the variance we would face even if the conditional portfolio value were available analytically and it has also appeared in SNS method \citep[see, e.g.,][]{zhang2021}. The second term is the additional variability from simulating that value and randomizing the level. It is this second component that motivates variance reduction within each scenario.

We use the classical method of antithetic variates \citep[Section~4.2]{glasserman2004monte}. Given $X$, let $\xi$ denote the random inputs for one continuation path, and choose a transformation $T$ such that $T(\xi)$ has the same conditional distribution as $\xi$. Write $Y^+=Y(X,\xi)$ and $Y^-=Y(X,T(\xi))$. We use the pair average $Y^{\mathrm{AV}}=(Y^++Y^-)/2$ as one inner response. Both paths have conditional mean $L(X)$, and
\begin{align*}
	\Var(Y^{\mathrm{AV}}\mid X) = \frac{1}{2}\left\{\Var(Y\mid X)+\operatorname{Cov}(Y^+,Y^-\mid X)\right\}.
\end{align*}
Two independent paths would give conditional variance $\Var(Y|X)/2$ at the same path count. Thus negative conditional covariance gives a gain at the level of the inner response.

The European-call portfolio illustrates why the pairing can work well. Conditional on the horizon price, the terminal price increases with a single Gaussian shock $G$, and the portfolio loss decreases with that price. Using $G$ for one continuation and $-G$ for the other makes the two losses move in opposite directions. For a barrier portfolio, a higher price can also trigger a knock-out, so the same monotonicity argument does not apply. We still pair the continuation paths, but assess the gain from their use through the performance of the resulting estimator. Section~\ref{sec:option-experiments} specifies the path transformations for both portfolios.

There are two distinct uses of pairing in this implementation. Pathwise antithetic variates combine two market paths to produce one inner response $Y^{\mathrm{AV}}$. The multilevel correction in \eqref{eq:delta} then splits independent copies of $Y^{\mathrm{AV}}$ into two halves and compares their positive-part values with the pooled value. We generate a fresh pair for the base response and independent pairs for the two halves, all conditional on the same $X$. Since $\E[Y^{\mathrm{AV}}|X]=L(X)$, the resulting randomized observation still estimates $\theta(u)$ without bias at each fixed $u$.

\section{Numerical Experiments}\label{sec:experiments}

This section evaluates the finite-sample implications of Theorems~\ref{thm:main} and \ref{thm:inference}. We compare the work-normalized MSE of the median-localized, cross-fitted estimator with the classical $\Gamma^{-2/3}$ behavior of conventional nested simulation, and assess the coverage and length of the corresponding CIs. We also examine whether the predicted behavior persists as the conditional simulator becomes more complex. Accordingly, the Gaussian model provides a closed-form benchmark, the European portfolio evaluates efficiency in a standard pricing problem, and the barrier portfolio serves as a path-dependent stress test.

We consider two benchmark methods. The first benchmark is conventional nested CVaR estimation. Its budget allocation uses inner- and outer-level sample sizes proportional to $\Gamma^{1/3}$ and $\Gamma^{2/3}$, respectively. During the implementation, 10\% of the budget is assigned to a pilot run with equal inner- and outer-level sample sizes to estimate the allocation constants. For interval estimation, we use a separate nested run with inner and outer sample sizes proportional to $\Gamma^{1/3+\epsilon}$ and $\Gamma^{2/3-\epsilon}$, where $\epsilon=1/12$. The larger inner allocation makes the bias in the interval center asymptotically negligible. In the two option examples, we also report the two-level CI procedure of \citet{lan2010}.

For each example, we use budgets $\Gamma\in\{1,2,4,8,16,32,64,128,256\}\times10^4$ and generate 1,000 independent macro-replications at every budget. 
We compare the bias, variance, MSE, coverage probability and width length with the benchmark methods. The proposed estimator uses the geometric level distribution with $\gamma=5/4$, as suggested by the work-variance calculation in Section~\ref{sec:additional}. 
In the experiment implementation $q_s$ is the smallest odd integer at least $\max\{3,\lceil\frac12\log(\max\{s,3\})\rceil\}$. The number of outer records is chosen in advance from expected work per record, rounded down to an even number (with a minimum of four).

\subsection{Gaussian toy example}\label{sec:toy-experiment}

The first example is the Gaussian nested model studied by \citet{gordy2010}. Let $X\sim N(0,\sigma_L^2)$ and $Y|X\sim N(X,\sigma_\varepsilon^2)$, so that $L(X)=\E[Y|X]=X$. We set $\nu=3$, $\eta=3$, $d=100$, $\alpha=0.99$, and take $\sigma_L=\sqrt{1+\nu^2/d}$ and $\sigma_\varepsilon=\eta/\sqrt d$. Let $\Phi_0$ and $\phi$ denote the standard normal distribution and density functions. The benchmark values are $u_\alpha=\sigma_L\Phi_0^{-1}(\alpha)$, $v_\alpha=(1-\alpha)^{-1}\sigma_L\phi\{\Phi_0^{-1}(\alpha)\}$, and we set $\mathcal U=[-1,5]$.

\begin{figure}[htbp]
\centering
\includegraphics[width=0.96\textwidth]{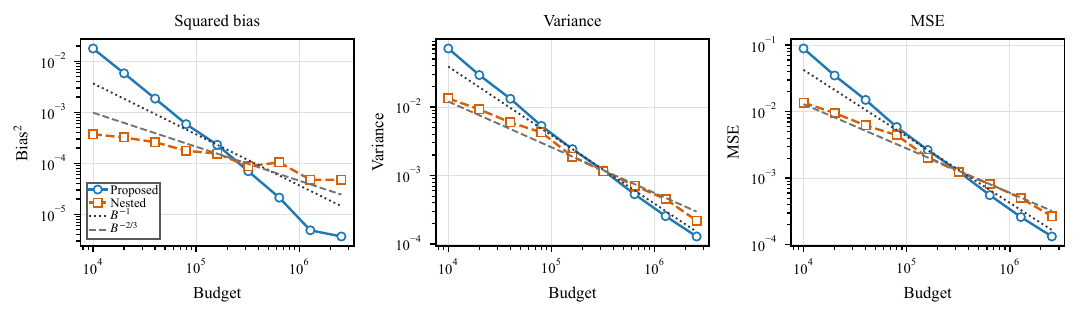}
\caption{Squared bias, variance, and MSE for the Gaussian model. Randomized debiasing has a larger finite-budget variance constant, but the proposed MSE approaches the inverse-budget benchmark while conventional nested simulation follows the slower $B^{-2/3}$ rate.}
\label{fig:toy-rates}
\end{figure}

Figure~\ref{fig:toy-rates} highlights the results of different methods on Gaussian nested model. At small budgets, conventional nested simulation remains competitive because randomized debiasing incurs a larger variance constant ($\Var[Z(u_{\alpha})] = \Var[(L-u_\alpha)^+] + \E[\Var[Z(u_\alpha)|X]] > \Var[(L-u_\alpha)^+]$). As the budget increases, the variance and MSE of the proposed estimator become approximately parallel to the $\Gamma^{-1}$ reference line, whereas the MSE of the nested estimator follows the slower $\Gamma^{-2/3}$ rate. Meanwhile, the squared bias of the proposed estimator becomes negligible relative to its variance. Consequently, in the large-budget regime, the dominant error behaves as if the threshold were known. This behavior is consistent with the oracle-equivalent expansion established in Theorem~\ref{thm:main}. The comparison therefore demonstrates an asymptotic rate advantage.

\begin{figure}[htbp]
\centering
\includegraphics[width=0.70\textwidth]{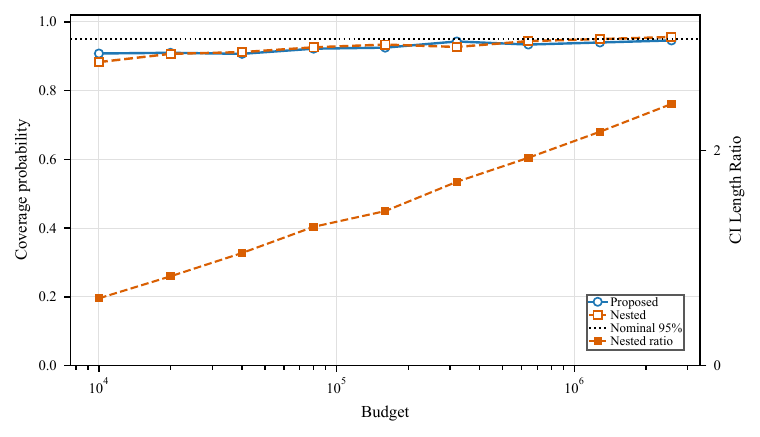}
\caption{Coverage probability and interval-length ratio for the Gaussian toy example. The dashed horizontal line is the nominal 95\% level; a length ratio larger than one means that the proposed interval is shorter.}
\label{fig:toy-coverage}
\end{figure}

Figure~\ref{fig:toy-coverage} reports the corresponding empirical coverage and interval lengths. At smaller budgets, both procedures exhibit modest undercoverage, but their coverage probabilities approach the nominal level as the budget increases. The nested interval is initially comparable in length to, or shorter than, the proposed interval. However, the ratio of the nested interval length to the proposed interval length increases with the budget and eventually exceeds one. Thus, the MSE-rate advantage of the proposed procedure translates into shorter intervals at large budgets while maintaining coverage close to the nominal level. This pattern is consistent with Theorems \ref{thm:main} and \ref{thm:inference}.

\subsection{Option examples}\label{sec:option-experiments}

We next examine two option portfolios. The European-call example is based on the first experiment in \citet{cheng2022}, whereas the barrier-call example is based on the first portfolio in \citet{zhang2021}. Each portfolio comprises one unit of three call options with strikes $90$, $100$, and $110$. The underlying asset starts at $S_0=100$ and follows a geometric Brownian motion under the physical measure, with drift $\mu=0.08$ and volatility $\sigma=0.20$, until the risk horizon $\tau=1/52$. Conditional on the state at $\tau$, the asset price is simulated under the risk-neutral measure, with drift $r=0.05$, until maturity $T=1/12$. We set $\alpha=0.90$ throughout.

For the European-call portfolio, the state variable is $X=S_\tau$. Let $V_0$ denote the initial Black-Scholes value of the portfolio. A single conditional simulation produces the loss response
\begin{equation*}
Y=V_0-e^{-r(T-\tau)}\sum_{K_j\in\{90,100,110\}}(S_T-K_j)^+.
\end{equation*}
The conditional mean loss $L(S_\tau)$ can be evaluated exactly using the Black-Scholes formula. Because $L(S_\tau)$ is decreasing in $S_\tau$ and $S_\tau$ is lognormally distributed under the physical measure, the reference VaR is obtained by evaluating $L$ at the $(1-\alpha)$-quantile of $S_\tau$. The reference CVaR is then computed by one-dimensional integration over the corresponding lower tail of $S_\tau$. This calculation yields $u_\alpha=5.2106$ and $v_\alpha=6.6007$.

For the barrier portfolio, the three calls are continuously monitored up-and-out options with a common barrier $\overline H=120$. Let $M_t=\sup_{0\leq s\leq t}S_s$ and define the state variable as $X=(S_\tau,M_\tau)$. The initial portfolio value $V_0$ is computed using the up-and-out Black-Scholes formula. A single conditional loss response is
\begin{equation*}
Y=V_0-e^{-r(T-\tau)}\sum_{K_j\in\{90,100,110\}}(S_T-K_j)^+\one\{M_T<\overline H\}.
\end{equation*}
If $M_\tau\geq\overline H$, all three options have already been knocked out by time $\tau$, so that $Y=V_0$ deterministically. Otherwise, the conditional simulation accounts separately for the options that remain active at $\tau$. We partition $[0,T]$ into 52 equal time intervals, with grid points $t_j=jT/52$, $j=0,...,52$. Because $T=1/12$ and $\tau=1/52$, the risk horizon coincides with $t_{12}$, leaving 40 intervals for the conditional continuation from $\tau$ to $T$. A Brownian-bridge correction is applied between consecutive grid points to account for continuous barrier monitoring. To obtain benchmark values without inner-simulation error, we generate a large independent outer sample of $(S_\tau,M_\tau)$ and evaluate $L(X)$ analytically at each sampled state. Specifically, an option contributes zero if its barrier has already been breached by time $\tau$. Otherwise, its conditional value is computed using the up-and-out Black-Scholes formula with initial price $S_\tau$ and remaining maturity $T-\tau$. This procedure yields the reference values $u_\alpha=4.6628$ and $v_\alpha=6.0534$. For both option examples, we set $\mathcal U=[0,14]$, which contains the corresponding reference VaR.

In both option examples, the proposed method incorporates pathwise antithetic variates \citep{glasserman2004monte} to reduce conditional simulation variance ($\E[\Var[Z(u_\alpha)|X]]$). This construction is distinct from the antithetic multilevel coupling in \eqref{eq:delta} and it is applied within each conditional replication and preserves the conditional mean $L(X)$. Specifically, let $\xi$ collect the random variables driving one conditional continuation, and let $\xi'$ denote their antithetic transform. We replace each inner response by
\begin{equation}\label{eq:option-av-response}
Y^{\mathrm{AV}}(X,\xi)=\frac12\{Y(X,\xi)+Y(X,\xi')\}.
\end{equation}
Because $\xi'$ has the same conditional distribution as $\xi$, we have $\E[Y^{\mathrm{AV}}(X,\xi)|X]=L(X)$. Consequently, the telescoping target is preserved, and opposite folds are still independent.

For the European-call portfolio, let $G\sim N(0,1)$ denote the terminal Gaussian shock. The paired terminal prices are generated as $S_T^{\pm}=S_\tau\exp\{(r-{\sigma^2}/{2})(T-\tau)\pm\sigma\sqrt{T-\tau}\,G\}$, and the associated portfolio losses are averaged. For the barrier portfolio, the antithetic continuation replaces each Gaussian increment $G_\ell$ by $-G_\ell$ and each auxiliary uniform random variable $U_\ell$ used in the Brownian-bridge crossing test by $1-U_\ell$, for $\ell=1,...,40$. If the options have already been knocked out by $\tau$, the response is deterministic and no conditional continuation is required. Both members of each antithetic pair are counted separately against the simulation budget.

Because the leading variance constant of the proposed estimator contains a component driven by conditional simulation variance, antithetic averaging provides a natural means of controlling this constant without altering the target risk measure. The reported option experiments evaluate the complete implementation with antithetic averaging and are not intended to isolate its incremental contribution through a separate ablation. The Gaussian example satisfies the density assumption, while the raw option responses can have point masses. For instance, all European calls can expire out of the money, giving $Y=V_0$ and placing $(L,Y-L)$ on a line with positive probability. Even with paired paths, both terminal prices can be below the lowest strike for sufficiently low $S_\tau$ and shocks near zero. In the barrier model early knock-out gives $(L,Y-L)=(V_0,0)$ with positive probability. The global joint-density assumption thus does not cover these examples and their rates are assessed empirically.

\subsubsection{European call portfolio}

\begin{figure}[htbp]
\centering
\includegraphics[width=0.96\textwidth]{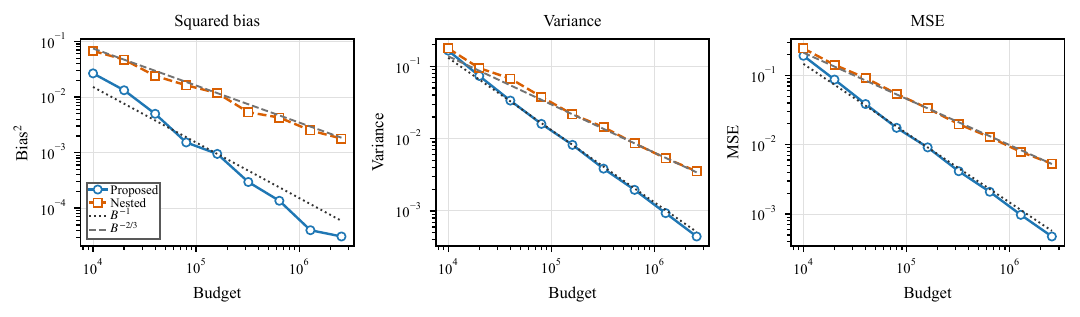}
\caption{Squared bias, variance, and MSE for the European option portfolio. The proposed estimator uses pathwise antithetic conditional responses and approaches the inverse-budget rate used as the benchmark in Theorem~\ref{thm:main}.}
\label{fig:euro-rates}
\end{figure}

Figure~\ref{fig:euro-rates} illustrates the convergence rate of different methods. The variance and MSE of the proposed estimator decline nearly in parallel with the $\Gamma^{-1}$ reference line, whereas the MSE of conventional nested simulation remains close to the slower $\Gamma^{-2/3}$ benchmark. Consequently, the performance gap widens as the budget increases. The slower rate of nested simulation arises from its intrinsic allocation tradeoff. In particular, the inner sample size must increase with the total budget to suppress the bias caused by conditional simulation noise moving scenarios across the kink, thereby limiting the number of outer scenarios that can be generated. The randomized contribution in our method is unbiased at every fixed threshold while using only a finite expected number of inner samples per outer scenario. After median localization and cross-fitting account for threshold estimation, the remaining squared bias decays faster than the variance and is therefore asymptotically negligible. The MSE is consequently dominated by its $O(\Gamma^{-1})$ variance term, recovering the regular Monte Carlo rate without a conventional nested allocation.

\begin{figure}[htbp]
\centering
\includegraphics[width=0.70\textwidth]{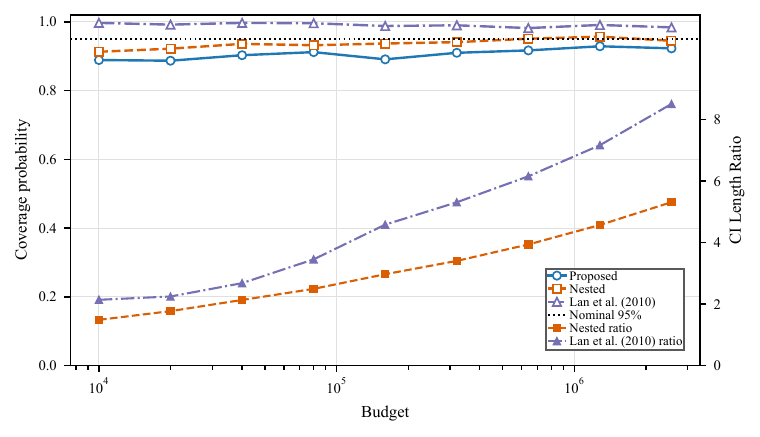}
\caption{Coverage probability and interval-length ratios for the European option portfolio. The dashed horizontal line is the nominal 95\% level; a ratio larger than one means that the corresponding competing interval is longer than the proposed interval.}
\label{fig:euro-coverage}
\end{figure}

Figure~\ref{fig:euro-coverage} compares the empirical coverage and average length of the CIs produced by the three methods. The proposed intervals are substantially shorter than both competing intervals, and this length advantage becomes more pronounced as the budget increases. However, their empirical coverage remains below the nominal $0.95$ level over the displayed budget range and does not improve monotonically, indicating that the asymptotic approximation has not yet fully stabilized. The conventional nested intervals move closer to nominal coverage as the inner allocation increases, whereas the intervals of \cite{lan2010} are conservative and substantially longer.

\subsubsection{Barrier option portfolio}

\begin{figure}[htbp]
\centering
\includegraphics[width=0.96\textwidth]{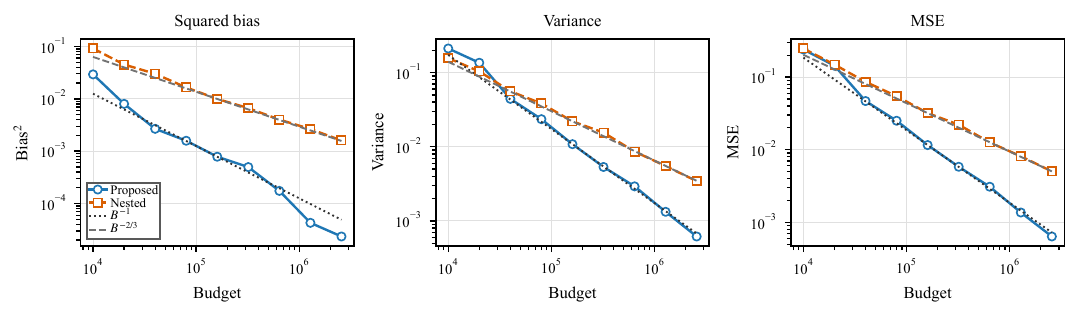}
\caption{Squared bias, variance, and MSE for the barrier option portfolio. The proposed estimator maintains an approximately inverse-budget MSE rate in the path-dependent, continuously monitored example.}
\label{fig:barrier-rates}
\end{figure}

The barrier portfolio provides a more demanding test because the conditional response depends on the simulated price path and is discontinuous at the knock-out boundary. Figure~\ref{fig:barrier-rates} shows that these additional complications do not alter the qualitative convergence behavior of the proposed estimator. Its variance and MSE track the $\Gamma^{-1}$ reference line over the larger budgets, while the nested MSE declines more slowly and the separation between the two methods becomes increasingly visible. Thus, the regular-rate behavior is not confined to terminal-payoff models with a one-dimensional outer state. It persists when conditional evaluation requires path simulation, continuous-monitoring corrections, and the enlarged state $(S_\tau,M_\tau)$.

\begin{figure}[htbp]
\centering
\includegraphics[width=0.70\textwidth]{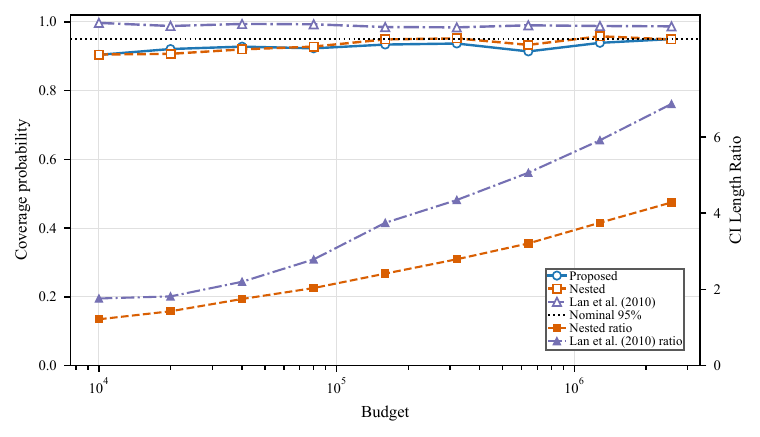}
\caption{Coverage probability and interval-length ratios for the barrier option portfolio. The dashed horizontal line is the nominal 95\% level; a ratio larger than one means that the corresponding competing interval is longer than the proposed interval.}
\label{fig:barrier-coverage}
\end{figure}

The inferential results in Figure~\ref{fig:barrier-coverage} are also more favorable than in the European example. The empirical coverage of both the proposed and conventional nested intervals approaches the nominal level as the budget increases. At the same time, the proposed intervals become progressively shorter relative to the nested intervals, indicating an increasing efficiency gain without an evident loss of coverage. The intervals of \cite{lan2010} remain conservative but are substantially longer. Together, the two figures show that the proposed estimator retains both its MSE advantage and reliable inferential performance in a path-dependent setting.

\section{Conclusion}\label{sec:conclusion}
In this paper, we develop an efficient simulation method for estimating the conditional value-at-risk (CVaR) of a conditional expectation. By combining randomized debiasing with median localization and cross-fitting, the proposed estimator overcomes the instability caused by optimizing a randomized objective and achieves the canonical Monte Carlo convergence rate. Under suitable regularity conditions, we establish an $O(\Gamma^{-1})$ MSE guarantee, derive the asymptotic distribution, and construct feasible CIs. Numerical experiments on a Gaussian nested model and two option portfolios demonstrate the effectiveness of the proposed method.

\bibliographystyle{informs2014}
\bibliography{references}
\newpage

\appendix

\section{Proof of Proposition~\ref{prop:fixed-threshold}}\label{app:fixed-threshold-proof}
{\bf{Proof.}} We first show that the expected inner-level sample size is finite. Specifically, the expected inner-level sample size is
\begin{align*}
    \E[1 + 2^K] = 1 + \sum_{k=1}^{\infty}2^k \Pp(K = k) = 1 + \sum_{k=1}^{\infty}2^{k}2^{-\gamma(k-1)} (1 - 2^{-\gamma}) < \infty,
\end{align*}
where the last inequality is due to $\gamma > 1$.

Next, we prove $\E[(\hat{\theta}_n(u) - \theta(u))^2] = O(n^{-1})$. Because $\{Z_i(u), i=1,2,...,n\}$ are i.i.d., $\E[(\hat{\theta}_n(u) - \theta(u))^2] = n^{-1}\Var[Z_1(u)] \leq n^{-1}\E[Z_1(u)^2]$. Therefore, it suffices to show that $\E[Z_1(u)^2] < \infty$. Note that 
\begin{align*}
    \E[Z_1(u)^2] & = \E\left[\left((Y_{10} - u)^+ + \frac{\Delta_{K_1}(u)}{p_{K_1}}\right)^2\right] \leq 2\E[((Y_{10} - u)^+)^2] + 2\E\left[\frac{\Delta_{K_1}^2(u)}{p_{K_1}^2}\right]\\
    & \leq 2\E[(Y-u)^2] + 2\sum_{k=1}^{\infty}\frac{\E[\Delta_k^2(u)]}{2^{-\gamma(k-1)}(1-2^{-\gamma})},
\end{align*}
where the first inequality is because for any $a, b \in \R$, $(a+b)^2 \leq 2a^2 + 2b^2$, and the second inequality is because for any $a \in \R$, $a^+ \leq |a|$. Since $\E[Y^4] < \infty$ and $u \in \mathcal{U}$ with $\mathcal{U}$ being a compact set, we only need to consider $\E[\Delta_k^2(u)]$.

Note that
\begin{align*}
    \Delta_k(u) = (L_{2^k} - u)^+ - \frac{1}{2}(L_{2^{k-1},1} - u)^+ - \frac{1}{2}(L_{2^{k-1},2} - u)^+,
\end{align*}
where $L_{2^k} = (L_{2^{k-1},1} + L_{2^{k-1},2})/2$. When $u$ lies outside the interval between $L_{2^{k-1},1}$ and $L_{2^{k-1},2}$, $\Delta_k(u) = 0$. Moreover, when $u$ lies between $L_{2^{k-1},1}$ and $L_{2^{k-1},2}$, it is easy to find that $|\Delta_k(u)| \leq |\Delta_k(L_{2^k})| = |L_{2^{k-1},1} - L_{2^{k-1},2}|/4$. Therefore,
\begin{align*}
    |\Delta_k(u)| \leq & \frac{1}{4}|L_{2^{k-1},1} - L_{2^{k-1},2}| \mathbf{1}\{\min\{L_{2^{k-1},1},L_{2^{k-1},2}\} \leq u \leq \max\{L_{2^{k-1},1},L_{2^{k-1},2}\}\} \\
    \leq & \frac{1}{4}(|L_{2^{k-1},1} - L| + |L_{2^{k-1},2} - L|)\\
    & \cdot \mathbf{1}\{\min\{L_{2^{k-1},1}-L,L_{2^{k-1},2}-L\} \leq u-L \leq \max\{L_{2^{k-1},1}-L,L_{2^{k-1},2}-L\}\}\\
    \leq & \frac{1}{2}\max\{|L_{2^{k-1},1} - L|, |L_{2^{k-1},2} - L|\} \mathbf{1}\{|L-u| \leq \max\{|L_{2^{k-1},1} - L|, |L_{2^{k-1},2} - L|\}\}.
\end{align*}
For nonnegative $a,b,d$, $\max\{a,b\}^2\mathbf{1}\{\max\{a,b\} \geq d\} \leq a^2 \mathbf{1}\{a \geq d\} + b^2 \mathbf{1}\{b \geq d\}$. Hence,
with $m=2^{k-1}$ and $A=L_{m,1}$ we obtain
\begin{align*}
\E[\Delta_k(u)^2]
    &\le \tfrac12\E\!\left[(A-L)^2\mathbf1\{|A-L|\ge |L-u|\}\right]\\
    &=\frac{1}{2m}\int_{\mathbb R} z^2
      \int_{u-|z|/\sqrt m}^{u+|z|/\sqrt m} f_m(y,z)\,dy\,dz\\
    &\le m^{-3/2}\int_{\mathbb R}|z|^3p_{m,0}(z)\,dz=O(2^{-3k/2}),
\end{align*}
Because $\gamma < 3/2$, we have $E[Z_1(u)^2] < \infty$ and then $\E[(\hat{\theta}_n(u) - \theta(u))^2] = O(n^{-1})$.

The proof is complete.

\section{Proof of Proposition~\ref{prop:infinite-mse}}\label{app:failure}
Fix $n\geq1$, and write $T_n$ for Term~II in~\eqref{eq:error_decomp}. For a generic outer-level sample $X$, write $A_k=L_{2^{k-1},1}$, $B_k=L_{2^{k-1},2}$, and $C_k=(A_k+B_k)/2$. Define
\begin{align*}
    V_k=\frac{|A_k-B_k|}{4}\mathbf{1}_{\{C_k\in\mathcal U\}}.
\end{align*}
It follows from the definition of $\Delta_k(u)$ that for every $u$, $\Delta_k(u)\leq 0$ and $\Delta_k(C_k)=-|A_k-B_k|/4$.

{\textit{Step 1.}} We first study the relationship between $T_n$ and $V_k$.
Define
\begin{align*}
    R_n=\overline u+\frac{1}{(1-\alpha)n}\sum_{i=1}^n(Y_{i0}-\underline u)^+ -\Phi_n(u_\alpha).
\end{align*}
Then we have
\begin{align*}
    R_n \geq &\overline u+\frac{1}{(1-\alpha)n}\sum_{i=1}^n(Y_{i0}-\underline u)^+ - \left(u_\alpha + \frac{1}{(1-\alpha)n}\sum_{i=1}^n(Y_{i0}-u_\alpha)^+\right)\\
    =& (\overline u - u_\alpha) + \frac{1}{(1-\alpha)n}\sum_{i=1}^{n}\left((Y_{i0}-\underline u)^+ - (Y_{i0}-u_\alpha)^+\right) \geq 0,
\end{align*}
where the last inequality is due to $\underline u \leq u_\alpha \leq \overline u$. Moreover, combining $\E[Y^2] < \infty$ with Proposition \ref{prop:fixed-threshold} gives that $\E[R_n^2] < \infty$.

Note that $T_n = \Phi_n(\hat{u}_n^{naive}) - \Phi(\hat{u}_n^{naive}) - (\Phi_n(u_\alpha) - \Phi(u_\alpha)) \leq \Phi_n(u_\alpha) - \Phi(\hat{u}_n^{naive}) - (\Phi_n(u_\alpha) - \Phi(u_\alpha)) = \Phi(u_\alpha) - \Phi(\hat{u}_n^{naive}) \leq 0$. Moreover, $T_n = \Phi_n(\hat{u}_n^{naive}) - \Phi_n(u_\alpha) - (\Phi(\hat{u}_n^{naive}) - \Phi(u_\alpha)) \leq \Phi_n(\hat{u}_n^{naive}) - \Phi_n(u_\alpha) \leq \Phi_n(u) - \Phi_n(u_\alpha)$ holds for every $u \in \mathcal {U}$. When $C_{1,K_1} = (A_{1,K_1} + B_{1,K_1})/2 = (L_{2^{K_1 - 1},1}(X_1) + L_{2^{K_1 - 1},2}(X_1))/2 \in \mathcal{U}$, where $A_{1,K_1} = L_{2^{K_1 - 1},1}(X_1)$ and $B_{1,K_1} = L_{2^{K_1 - 1},2}(X_1)$, we have
\begin{align}\label{eq:relation_TR}
    T_n \leq \Phi_n(C_{1,K_1}) - \Phi_n(u_\alpha) \leq R_n - \frac{V_{1,K_1}}{(1-\alpha)n\Pp(K=K_1)},
\end{align}
where $V_{1,K_1} = 4^{-1}|A_{1,K_1} - B_{1,K_1}|\mathbf{1}_{\{C_{1,K_1}\in\mathcal U\}}$. When $C_{1,K_1} \notin \mathcal{U}$, equation \eqref{eq:relation_TR} also holds because $V_{1,K_1} = 0$ and $T_n \leq 0 \leq R_n$. Therefore,
\begin{align*}
    \frac{V_{1,K_1}^2}{(1-\alpha)^2n^2\Pp(K=K_1)^2}\leq(R_n-T_n)^2\leq2R_n^2+2T_n^2.
\end{align*}
Taking expectation gives
\begin{align*}
    \mathbb{E}[T_n^2]+\mathbb{E}[R_n^2] \geq \frac{1}{2(1-\alpha)^2n^2}\sum_{k=1}^{\infty}\frac{\mathbb{E}[V_k^2]}{\Pp(K=k)}.
\end{align*}
Since $\E[R_n^2] < \infty$, to show that $\E[T_n^2] = \infty$ for every $n$, it remains to prove that $\sum_{k=1}^{\infty}(\Pp(K=k))^{-1}\E[V_k^2]=\infty$ and we study this series in the following.

{\textit{Step 2.}} According to Assumption \ref{ass:identification}, there exists an interval $J = [r,s] \subseteq \mathcal{U}$ such that $\Pp(L \in J) = \int_{r}^{s}f_L(x)dx > 0$ and $d = \operatorname{dist}(J,\mathbb{R}\setminus\mathcal U)>0$. It is easy to find that 
\begin{align*}
    \mathbf{1}_{\{C_k\in\mathcal U\}} \geq \mathbf{1}_{\{L\in J\}}-\frac{(C_k-L)^2}{d^2}.
\end{align*}
Then, 
\begin{align}\label{eq:lowerboundofVk}
    16\E[V_k^2] = \E[(A_k-B_k)^2 \mathbf{1}_{\{C_k \in \mathcal{U}\}}] \geq \E[(A_k-B_k)^2 \mathbf{1}_{\{L \in J\}}] - \frac{1}{d^2}\E[(A_k - B_k)^2(C_k-L)^2].
\end{align}
Next, we consider the two terms on the right hand side (RHS) of \eqref{eq:lowerboundofVk}.

First, we study the first term on the RHS of \eqref{eq:lowerboundofVk}. 
\begin{align}\label{eq:lowerboundofVk1}
    \mbox{The first term on the RHS of \eqref{eq:lowerboundofVk}} \leq \frac{4}{2^{k-1}}\E[\tilde{Z}_{2^{k-1}}^2\mathbf{1}_{\{L \in J\}}] = O(2^{-k}).
\end{align}

Second, we study the second term on the RHS of \eqref{eq:lowerboundofVk}.
\begin{align}\label{eq:lowerboundofVk2}
    \mbox{The second term on the RHS of \eqref{eq:lowerboundofVk}} =& \frac{\E\bigl[((A_k-L)^2-(B_k-L)^2)^2\bigr]}{4d^2} \leq \frac{\E[(A_k-L)^4+(B_k-L)^4]}{4d^2}\nonumber\\
    =& \frac{\E[\tilde{Z}_{2^{k-1}}^4]}{2^{2k-1}d^2} = O(2^{-2k}),
\end{align}
where the last equality is because $\E[Y^4] < \infty$ implies $\E[\tilde{Z}_{2^{k-1}}^4] < \infty$. 

Combining \eqref{eq:lowerboundofVk1} and \eqref{eq:lowerboundofVk2} gives that $\E[V_k^2] = O(2^{-k})$. Then, $\sum_{k=1}^{\infty}(\Pp(K=k))^{-1}\E[V_k^2] = \sum_{k=1}^{\infty}\frac{2^{\gamma(k-1)}}{1-2^{-\gamma}}\E[V_k^2] = \sum_{k=1}^{\infty}O(2^{(\gamma-1)k}) = \infty$. Therefore, $\E[T_n^2]+\E[R_n^2] = \infty$. Since $\E[R_n^2] < \infty$, we have $\E[T_n^2] = \infty$.

The proof is complete.

\section{Proof of Proposition~\ref{prop:naive-probability}}\label{app:naive-weak-proof}

{\textbf{Proof.}} We first prove consistency of $\hat{u}_n^{naive}$, which allows the rate analysis to be restricted to a neighborhood of $u_\alpha$. According to the definition of $\Delta_k(u)$, we have $\sup_{u\in\mathcal U}|\Delta_k(u)|\leq \sup_{u\in\R}|\Delta_k(u)| = |\Delta_k(C_k)| = |A_k-B_k|/4$, where $A_k$, $B_k$ and $C_k$ are defined in Appendix \ref{app:failure}. Therefore,
\begin{align*}
\E\left[\sup_{u\in\mathcal U}|\Delta_k(u)|\right] &\leq \frac{1}{4}\E[|A_k - B_k|] = \frac{1}{4}\E[|A_k - L - (B_k - L)|] \leq \frac{1}{4}\E[|A_k - L|] + \frac{1}{4}\E[|B_k - L|] \\
&= \frac{1}{2} \frac{1}{2^{(k-1)/2}} \E[|\tilde{Z}_{2^{k-1}}|] \leq \frac{1}{2^{(k+1)/2}}\sqrt{\E[\tilde{Z}_{2^{k-1}}^2]} = O(2^{-k/2}).
\end{align*}
Conditioning on $K$ then yields
\begin{align}
\E\left[\sup_{u\in\mathcal U}\left|\frac{\Delta_K(u)}{p_K}\right|\right]&=\sum_{k\ge1}\E\left[\sup_{u\in\mathcal U}|\Delta_k(u)|\right]<\infty.\label{eq:L1-envelope}
\end{align}
In addition, $\sup_{u\in\mathcal U}(Y^{(0)}-u)^+ \leq |Y^{(0)}|+\max\{|\underline u|,|\overline u|\}$ and for any outer-level sample $X_i$, $Z_i(u)$ is continuous on compact $\mathcal U$. Then, it follows from Chapter 7 in \cite{shapiro2014} that
\begin{equation*}
\sup_{u\in\mathcal U}|\Phi_n(u)-\Phi(u)| \longrightarrow 0,\quad\text{almost surely}.
\end{equation*}
Under Assumption~\ref{ass:identification}, continuity and compactness give a strictly positive population objective gap outside every fixed neighborhood of the unique minimizer. Uniform convergence therefore implies $\hat{u}_n^{naive} \to u_\alpha$ almost surely.

In the following, we derive the convergence rate of $\hat{u}_n^{naive}$. For $0<h\leq h_0$, where $h_0$ is a small constant, define
\begin{equation*}
F_{k,h} = \sup_{u\in\mathcal U:|u-u_\alpha|\le h} |\Delta_k(u)-\Delta_k(u_\alpha)|.
\end{equation*}
Let $a_k=2^{-k/2}$, $I_h=[u_\alpha-h,u_\alpha+h]$, $R_k=\max\{|A_k-L|,|B_k-L|\}$. The function $\Delta_k(\cdot)$ is a triangular downward notch supported on the interval between $A_k$ and $B_k$. Its absolute slopes are $1/2$, and its depth is bounded by $|A_k-B_k|/4$. Moreover, if $R_k<\operatorname{dist}(L,I_h)$, then $A_k$ and $B_k$ lie on the same side of $I_h$, so the notch does not intersect $I_h$ and hence $F_{k,h} = 0$. Consequently,
\begin{align}
F_{k,h}\leq &\min\left\{\frac{h}{2},\frac{|A_k-B_k|}{4}\right\} \mathbf 1\left\{ R_k\ge\operatorname{dist}(L,I_h) \right\}\nonumber \\
\leq &\min\left\{\frac{h}{2},\frac{|A_k-L| + |B_k-L|}{4}\right\} \mathbf 1\left\{ R_k\ge\operatorname{dist}(L,I_h) \right\}\nonumber \\
\leq &\frac{1}{2} \min\{h, R_k\} \mathbf 1\left\{ R_k\ge\operatorname{dist}(L,I_h) \right\}. \label{eq:prop2-notch-bound}
\end{align}

For $q\in\{1,2\}$ we have
\begin{align*}
    F_{k,h}^q \leq &\frac{1}{2^q}\min\{h,R_k\}^q \mathbf 1\left\{ R_k\ge\operatorname{dist}(L,I_h) \right\}\\
    \leq &\frac{1}{2^q}\min\{h,|A_k - L|\}^q \mathbf 1\left\{ |A_k - L|\ge\operatorname{dist}(L,I_h) \right\} \\
    &+ \frac{1}{2^q}\min\{h,|B_k - L|\}^q \mathbf 1\left\{ |B_k - L|\ge\operatorname{dist}(L,I_h) \right\},
\end{align*}
where the second inequality is because for any positive number $a, b, d$, $\max\{a,b\}^2\mathbf{1}\{\max\{a,b\} \geq d\} \leq a^2 \mathbf{1}\{a \geq d\} + b^2 \mathbf{1}\{b \geq d\}$. Since $A_k$ and $B_k$ have the same distributions, we have 
\begin{align*}
    \E[F_{k,h}^q] \leq &2^{-(q-1)} \E[\min\{h,|A_k - L|\}^q \mathbf 1\{ |A_k - L|\ge\operatorname{dist}(L,I_h) \}]\\
    \leq& 2^{-(q-1)}\int_{-\infty}^{\infty}\min\{h,\sqrt{2}a_k |z|\}^q \int_{u_\alpha - h - \sqrt{2}a_k|z|}^{u_\alpha + h + \sqrt{2}a_k|z|} f_{2^{k-1}}(y,z)dy dz\\
    \leq& 2^{-(q-2)}\int_{-\infty}^{\infty}\min\{h,\sqrt{2}a_k |z|\}^q (h + \sqrt{2}a_k|z|)p_{2^{k-1},0}(z)dz.
\end{align*}
When $h \leq a_k$, $\E[F_{k,h}^q] \leq 2^{-(q-2)}h^q a_k (1 + \sqrt{2}\int_{-\infty}^{\infty}|z|p_{2^{k-1},0}(z)dz)$. When $h \geq a_k$, $\E[F_{k,h}^q] \leq 2^{-(q/2-2)}\int_{-\infty}^{\infty}a_k^q |z|^q (h + \sqrt{2}a_k|z|)p_{2^{k-1},0}(z)dz \leq 2^{-(q/2-2)}h a_k^{q}\int_{-\infty}^{\infty} |z|^q (1 + \sqrt{2}|z|)p_{2^{k-1},0}(z)dz$. According to Assumption \ref{ass:regular_condition}, $\int_{-\infty}^{\infty}|z|p_{2^{k-1},0}(z))dz$, $\int_{-\infty}^{\infty}|z|^qp_{2^{k-1},0}(z))dz$ and $\int_{-\infty}^{\infty}|z|^{q+1}p_{2^{k-1},0}(z))dz$ are bounder above from infinity when $q \in \{1,2,3\}$. Therefore, there exists a constant $C$ such that 
\begin{align}
\mathbb E[F_{k,h}]&\le Ch2^{-k/2},\label{eq:prop2-F-first}\\
\mathbb E[F_{k,h}^2]&\le C
\begin{cases}
h^22^{-k/2},&h\le2^{-k/2},\\
h2^{-k},&h>2^{-k/2}.
\end{cases}
\label{eq:prop2-F-second}
\end{align}

Next, let $D_i$ denote the $i$th randomized sample, including $X_i, K_i$ and $Y_{ij}$ for $j = 0,1,...,2^{K_i}$. For any measurable function $g$ of one randomized sample, define
\begin{equation*}
	Pg:=\E[g(D_1)],\quad P_ng:=\frac{1}{n}\sum_{i=1}^n g(D_i),\quad \mathbb{G}_ng:=\sqrt n(P_n-P)g.
\end{equation*}
Thus, $P$ denotes expectation under the distribution of one randomized sample, $P_n$ denotes the empirical average over the $n$ independent randomized samples, and $\mathbb G_n$ is the corresponding centered empirical process.

For each $k\geq1$, define the class
\begin{equation*}
	\mathcal F_{k,h}:=\left\{\frac{\mathbf 1\{K=k\}}{p_k}\{\Delta_k(u)-\Delta_k(u_\alpha)\}:u\in\mathcal U,\ |u-u_\alpha|\leq h\right\},
\end{equation*}
whose envelope is $\mathbf 1\{K=k\}F_{k,h}/p_k$ with $p_k = \Pp(K=k)$. For any one record and any ordinate, the subgraph membership indicator changes only a bounded number of times as $u$ varies: each sample curve is continuous and affine on at most four pieces. Thus $N$ record--ordinate pairs yield at most $C N+1$ distinct membership patterns (including ties), uniformly in $k,h$. This gives a uniform finite VC dimension. By the VC maximal inequality \citep{vanderVaartWellner1996}, with a constant independent of $n,k,h$,
\begin{equation*}
	\mathbb E\left[\sup_{g\in\mathcal F_{k,h}}|\mathbb G_ng|\right]\leq C_{\mathrm{vc}}\left(\E\left[\left(\frac{\mathbf 1\{K=k\}}{p_k}F_{k,h}\right)^2\right]\right)^{1/2} = C_{\mathrm{vc}}\left(p_k^{-1}\mathbb E[F_{k,h}^2]\right)^{1/2}.
\end{equation*}

Moreover,
\begin{align*}
	\sup_{g\in\mathcal F_{k,h}}|(P_n-P)g|&\leq \sup_{g\in\mathcal F_{k,h}}|P_n g| + \sup_{g\in\mathcal F_{k,h}}|Pg| \leq \sup_{g\in\mathcal F_{k,h}}P_n|g| + \sup_{g\in\mathcal F_{k,h}}P|g|\\
    &\leq P_n\left[\frac{\mathbf 1\{K=k\}}{p_k}F_{k,h}\right]+P\left[\frac{\mathbf 1\{K=k\}}{p_k}F_{k,h}\right],
\end{align*}
where the last inequality is due to $|g| \leq p_k^{-1}\mathbf 1\{K=k\}F_{k,h}$ holds for every $g \in \mathcal{F}_{k,h}$. Taking expectations and using $\E[P_nf]=Pf$ gives
\begin{equation*}
	\mathbb E\left[\sup_{g\in\mathcal F_{k,h}}|\mathbb G_ng|\right]\leq2\sqrt n\,\mathbb E[F_{k,h}].
\end{equation*}
Combining the preceding two bounds yields
\begin{equation}\label{eq:empirical-level-bound}
	\E\left[\sup_{g\in\mathcal F_{k,h}}|\mathbb G_ng|\right]\leq\min\left\{C_{\mathrm{vc}}\left\{p_k^{-1}\E[F_{k,h}^2]\right\}^{1/2}, 2\sqrt n\E[F_{k,h}]\right\}.
\end{equation}

Define $k_h=\lfloor\log_2(h^{-2})\rfloor$, so $2^{-(k_h+1)/2}<h\leq2^{-k_h/2}$. For $k\leq k_h$, the first bound in \eqref{eq:empirical-level-bound} and \eqref{eq:prop2-F-second} give
\begin{align*}
\sum_{k\leq k_h}\E\left[\sup_{g\in\mathcal F_{k,h}}|\mathbb G_ng|\right] \leq &C_{\mathrm{vc}}\sum_{k \leq k_h}\left\{p_k^{-1}\E[F_{k,h}^2]\right\}^{1/2} \leq C_{\mathrm{vc}}C^{1/2}\sum_{k\leq k_h}(1-2^{-\gamma})^{-1/2}2^{\gamma(k-1)/2}h2^{-k/4}\\
=& O\left(h\sum_{k\leq k_h}2^{(\gamma/2-1/4)k}\right) = O(h2^{(\gamma/2-1/4)k_h}) = O(h^{3/2-\gamma}),
\end{align*}
where $a_n = O(b_n)$ means that there exists a constant $\tilde{C}$ such that $a_n \leq \tilde{C} b_n$ holds for sufficiently large $n$. For $k>k_h$, we have 
\begin{equation}\label{eq:high-level-options}
\E\left[\sup_{g\in\mathcal F_{k,h}}|\mathbb G_ng|\right] = O(h^{1/2}2^{(\gamma-1)k/2}),\quad \E\left[\sup_{g\in\mathcal F_{k,h}}|\mathbb G_ng|\right] = O(\sqrt nh2^{-k/2}).
\end{equation}
The first term in \eqref{eq:high-level-options} increases with $k$, while the second term in \eqref{eq:high-level-options} decreases. Denote their crossing index $k^*$ by $k^* = \min\{k: 2^k \geq (nh)^{1/\gamma}\}$. Set $r_n=n^{-1/(1+2\gamma)}$. Note that if $h\geq r_n$, then $nh^{1+2\gamma}\geq1$, so $(nh)^{1/\gamma}\geq h^{-2}$. Therefore, for $h\geq r_n$, $2^{k^*} \geq (nh)^{1/\gamma}\geq h^{-2}$, and hence $k^*\geq k_h$. Summing the increasing sequence in \eqref{eq:high-level-options} for $k_h<k\leq k^*$ and the decreasing sequence for $k>k^*$ gives
\begin{equation*}
\sum_{k>k_h}\E\left[\sup_{g\in\mathcal F_{k,h}}|\mathbb G_ng|\right] = O\left(n^{(\gamma-1)/(2\gamma)}h^{1-1/(2\gamma)}\right).
\end{equation*}
The base class $\{(Y_0-u)^+-(Y_0-u_\alpha)^+:|u-u_\alpha|\leq h\}$ has envelope $h$ (function $(\cdot - u)^+$ is 1-Lipschitz) and the same type of finite-dimensional subgraph bound, so its expected empirical supremum is at most $O(h)$. Combining the bounds, and setting $\beta=3/2-\gamma$ and $\vartheta=1-1/(2\gamma)$, we obtain
\begin{equation}\label{eq:local-modulus}
\E\left[\sup_{|u-u_\alpha|\leq h,\,u\in\mathcal{U}}|\mathbb G_n\{Z(u)-Z(u_\alpha)\}|\right] = O(\{h^\beta+n^{(\gamma-1)/(2\gamma)}h^\vartheta\}), \quad r_n\leq h\leq h_0.
\end{equation}

The definition of $r_n$ gives the identities
\begin{equation*}
r_n^\beta=\sqrt n\,r_n^2,\quad n^{(\gamma-1)/(2\gamma)}r_n^\vartheta=\sqrt n\,r_n^2.
\end{equation*}
Also $\vartheta-\beta=(\gamma-1)(2\gamma+1)/(2\gamma)>0$ and $\vartheta<1$. Substituting $h=tr_n$ for $1\leq t\leq h_0/r_n$ in \eqref{eq:local-modulus} therefore gives
\begin{equation}\label{eq:rate-modulus}
\E\left[\sup_{|u-u_\alpha|\leq tr_n,\,u\in\mathcal{U}}|\mathbb G_n\{Z(u)-Z(u_\alpha)\}|\right] = O(\sqrt n\,r_n^2t^\vartheta).
\end{equation}

We now translate this bound into a rate for the minimizer $\hat{u}_n^{naive}$. Fix $M>1$. For each $j\geq0$ such that $2^jMr_n<h_0$, define $S_{j,n}=\{u\in\mathcal{U}:2^jMr_n<|u-u_\alpha|\leq\min(2^{j+1}Mr_n,h_0)\}$.
If $\hat u_n^{naive}\in S_{j,n}$, the minimizing inequality and the expansion in \eqref{eq:asympt_Phi} imply that there exists a constant $c_0>0$ such that 
\begin{align*}
0&\geq\Phi_n(\hat u_n^{naive})-\Phi_n(u_\alpha)\\
&=\Phi(\hat u_n^{naive})-\Phi(u_\alpha)+(1-\alpha)^{-1}(P_n-P)\{Z(\hat u_n^{naive})-Z(u_\alpha)\}\\
&\geq c_0(2^jMr_n)^2+(1-\alpha)^{-1}(P_n-P)\{Z(\hat u_n^{naive})-Z(u_\alpha)\}.
\end{align*}
Let $h_{j,n}=\min(2^{j+1}Mr_n,h_0)$. The preceding display implies that
\[
\{\hat u_n^{naive}\in S_{j,n}\} \subseteq \{\sup_{|u-u_\alpha| \leq h_{j,n}}|\mathbb G_n\{Z(u)-Z(u_\alpha)\}| \geq c_0(1-\alpha)\sqrt{n}(2^jMr_n)^2\}.
\]
By Markov's inequality and \eqref{eq:rate-modulus},
\begin{equation}\label{eq:shell-probability}
\Pp(\hat u_n^{naive}\in S_{j,n}) = O\left(\frac{r_n^2(2^{j+1}M)^\vartheta}{(2^jMr_n)^2}\right) = O\left((2^jM)^{\vartheta-2}\right).
\end{equation}
Therefore,
\begin{equation}\label{eq:selector-tail}
\limsup_{n\to\infty}\Pp(|\hat u_n^{naive}-u_\alpha|>Mr_n) \le C\sum_{j=0}^{\infty}(2^jM)^{\vartheta-2} = O\left(M^{\vartheta-2}\right).
\end{equation}
Here the probability outside the local neighborhood is $o(1)$ by consistency. Since $\vartheta-2<0$, the right-hand side tends to zero as $M\to\infty$. This proves
\begin{align*}
\hat{u}_n^{naive}-u_\alpha=\Op(r_n)=\Op\left(n^{-1/(1+2\gamma)}\right).
\end{align*}

Next, we prove the fourth-moment lower bound in \eqref{eq:threshold-moment-lower}. We construct an event on which every minimizer of $\Phi_n$ lies outside a fixed neighborhood of $u_\alpha$, and then derive a lower bound for the probability of this event. According to Assumption~\ref{ass:identification}, we can choose a closed interval $J$ of positive length within the positive-density neighborhood of $u_\alpha$ such that $J\subset\operatorname{int}(\mathcal U)$, $\Pp(L\in J)>0$ and $\operatorname{dist}(J,\{u_\alpha\})>0$. Choose $\epsilon>0$ and a closed interval $J'$ such that, with $I=[u_\alpha-\epsilon,u_\alpha+\epsilon]$, $J\subset\operatorname{int}(J')$, $J'\subset\operatorname{int}(\mathcal U)$ and $I\cap J'=\varnothing$. All three intervals and $\epsilon$ are fixed independently of $n$ and $k$.

First, we show that the two half averages can lie in $J'$ and remain separated by a multiple of $2^{-k/2}$ with a probability bounded away from zero. The condition $\E[Y^4]<\infty$ implies that $\sigma^2(X)<\infty$ almost surely. Also, Assumption~\ref{ass:regular_condition} implies that $\sigma^2(X)>0$ almost surely. Indeed, if $\sigma^2(X)=0$, then $Y=L(X)$ conditionally on $X$, so $\tilde Z_1=0$ on this event. A positive probability for this event would contradict the existence of the joint density of $(L,\tilde Z_1)$.

Given $X$, the half averages $A_k$ and $B_k$ are independent, with conditional mean $L$ and conditional variance $\sigma^2(X)/2^{k-1}$. The conditional CLT therefore gives
\begin{equation*}
2^{k/2}(A_k-B_k)|X \Longrightarrow N(0,4\sigma^2(X)).
\end{equation*}
Let $G\sim N(0,1)$ be independent of $X$ and fix $t>0$. On $\{L\in J\}$, the conditional convergence of both half averages to $L$, together with $J\subset\operatorname{int}(J')$, gives
\begin{align*}
&\lim_{k\to\infty}\Pp\bigl(A_k,B_k\in J',|A_k-B_k|\geq t2^{-k/2}| X\bigr)=\Pp\bigl(2\sigma(X)|G|\geq t| X\bigr)>0.
\end{align*}
Consequently, Fatou's lemma yields
\begin{align*}
\liminf_{k\to\infty}\Pp\bigl(A_k,B_k\in J',|A_k-B_k|\geq t2^{-k/2}\bigr)\geq \E\left[\mathbf1\{L\in J\}\Pp\bigl(2\sigma(X)|G|\geq t| X\bigr)\right]>0.
\end{align*}
Thus, there are constants $\eta>0$ and $k_0\geq1$, independent of $n$ and $k$, such that $\Pp(A_k,B_k\in J',|A_k-B_k|\geq t2^{-k/2})\geq2\eta$ for every $k\geq k_0$. Choose a fixed constant $M_0>0$ such that $\Pp(|Y^{(0)}|>M_0)<\eta$, and define $\mathcal A_k=\{A_k,B_k\in J',|A_k-B_k|\geq t2^{-k/2},|Y^{(0)}|\leq M_0\}$.
For every $k\geq k_0$, $\Pp(\mathcal A_k)\geq\Pp\bigl(A_k,B_k\in J',|A_k-B_k|\geq t2^{-k/2}\bigr)-\Pp(|Y^{(0)}|>M_0)\geq\eta$.

Next, we specify the level and the events used to obtain the lower bound. Let $\Delta_{i,k}$ denote the level-$k$ correction for sample $i$. Recall that $c_\alpha=(1-\alpha)^{-1}$, and write
\begin{equation*}
H_i(u)=u+c_\alpha Z_i(u),\quad \mathcal H_i=\sup_{u\in\mathcal U}|H_i(u)|,\quad M_{\mathcal U}=\max\{|\underline u|,|\overline u|\}.
\end{equation*}
By \eqref{eq:L1-envelope} and $\E|Y|<\infty$, we have
\begin{align*}
\E[\mathcal H_i]\leq M_{\mathcal U}+c_\alpha\left(\E|Y_{i0}|+M_{\mathcal U}+\E\left[\sup_{u\in\mathcal U}\left|\frac{\Delta_{i,K_i}(u)}{p_{K_i}}\right|\right]\right)<\infty.
\end{align*}
Choose a fixed constant $M_1>\E[\mathcal H_1]$. Also define $M_2=M_{\mathcal U}+c_\alpha(M_0+M_{\mathcal U})$. Then $|u+c_\alpha(Y_{i0}-u)^+|\leq M_2$ for all $u\in\mathcal U$ whenever $|Y_{i0}|\leq M_0$. Choose a fixed constant $D>0$ such that
\begin{equation*}
\frac{tD}{4(1-\alpha)(2^\gamma-1)}>2M_1+2M_2.
\end{equation*}
Let $k_n$ be the smallest positive integer satisfying $2^{(\gamma-1/2)k_n}\geq Dn$. For all sufficiently large $n$, $Dn\leq2^{(\gamma-1/2)k_n}<2^{\gamma-1/2}Dn$. Since $p_k=(2^\gamma-1)2^{-\gamma k}$, it follows that
\begin{align*}
(1-2^{-\gamma})D^{-\gamma/(\gamma-1/2)}n^{-1/(2\gamma-1)}\leq np_{k_n}\leq(2^\gamma-1)D^{-\gamma/(\gamma-1/2)}n^{-1/(2\gamma-1)}.
\end{align*}
In particular, $k_n\to\infty$ and $(n-1)p_{k_n}\to0$.

For sample $i$, let $\mathcal A_{i,k}$ denote the event $\mathcal A_k$ with its quantities evaluated at $X_i$, and define, for $n\geq2$,
\begin{align*}
\mathcal B_{i,n}&=\left\{K_j\ne k_n\text{ for all }j\ne i, \frac{1}{n-1}\sum_{j\ne i}\mathcal H_j\leq M_1\right\},\\
\mathcal E_{i,n}&=\{K_i=k_n\}\cap\mathcal A_{i,k_n}\cap\mathcal B_{i,n}.
\end{align*}
The law of large numbers and the preceding bound for $np_{k_n}$ give $\Pp(\mathcal B_{i,n}^c)\leq(n-1)p_{k_n}+\Pp\left(\frac{1}{n-1}\sum_{j\ne i}\mathcal H_j>M_1\right)\longrightarrow0$. This probability is the same for every $i$, because the samples are identically distributed. The event $\mathcal B_{i,n}$ depends only on samples other than $i$, and $K_i$ is independent of the outer- and inner-level variables in sample $i$. Hence, for all sufficiently large $n$,
\begin{align*}
\Pp(\mathcal E_{i,n})=p_{k_n}\Pp(\mathcal A_{k_n})\Pp(\mathcal B_{i,n})\geq\frac{\eta}{2}p_{k_n}.
\end{align*}
Moreover, $\mathcal E_{1,n},...,\mathcal E_{n,n}$ are disjoint, because each event requires that exactly its indexed sample has level $k_n$. Therefore,
\begin{equation*}
\Pp\left(\bigcup_{i=1}^n\mathcal E_{i,n}\right)=\sum_{i=1}^n\Pp(\mathcal E_{i,n})\geq\frac{\eta}{2}np_{k_n}.
\end{equation*}

We now show that, on $\mathcal E_{i,n}$, no minimizer of $\Phi_n$ belongs to $I\cap\mathcal U$. Write $k=k_n$, and let $A_{i,k}$ and $B_{i,k}$ be the two half averages for sample $i$, with $C_{i,k}=(A_{i,k}+B_{i,k})/2$. Since $A_{i,k},B_{i,k}\in J'$ and $J'$ is an interval disjoint from $I$, we have $C_{i,k}\in J'\subset\mathcal U$ and $\Delta_{i,k}(u)=0$ for all $u\in I$ and $\Delta_{i,k}(C_{i,k})=-\frac{|A_{i,k}-B_{i,k}|}{4}$.
For every $u\in I\cap\mathcal U$, the definition of $\mathcal B_{i,n}$ implies
\begin{align*}
\frac1n\sum_{j\ne i}\{H_j(C_{i,k})-H_j(u)\}\leq\frac2n\sum_{j\ne i}\mathcal H_j\leq\frac{2(n-1)}{n}M_1\leq2M_1.
\end{align*}
For sample $i$, the bound $|Y_{i0}|\leq M_0$ and the definition of $M_2$ give
\begin{align*}
\frac1n\{H_i(C_{i,k})-H_i(u)\}\leq\frac{2M_2}{n}-\frac{|A_{i,k}-B_{i,k}|}{4(1-\alpha)np_k}\leq\frac{2M_2}{n}-\frac{t2^{-k/2}}{4(1-\alpha)np_k}.
\end{align*}
Combining these inequalities and using $\Phi_n(u)=n^{-1}\sum_{j=1}^nH_j(u)$ yields
\begin{align*}
\Phi_n(C_{i,k})-\inf_{u\in I\cap\mathcal U}\Phi_n(u)&\leq2M_1+\frac{2M_2}{n}-\frac{t2^{-k/2}}{4(1-\alpha)np_k}\\
&=2M_1+\frac{2M_2}{n}-\frac{t}{4(1-\alpha)(2^\gamma-1)}\frac{2^{(\gamma-1/2)k}}{n}\\
&\leq2M_1+2M_2-\frac{tD}{4(1-\alpha)(2^\gamma-1)}<0,
\end{align*}
where the last two inequalities follow from the definitions of $k_n$ and $D$, respectively. Consequently, every minimizer lies outside $I$, so $|\hat u_n^{naive}-u_\alpha|\geq\epsilon$ on $\bigcup_{i=1}^n\mathcal E_{i,n}$.

Finally, define the positive constant $c_4=\frac{\epsilon^4\eta}{2}(1-2^{-\gamma})D^{-\gamma/(\gamma-1/2)}$. All the quantities in $c_4$ were fixed independently of $n$. The preceding probability bound gives, for all sufficiently large $n$,
\begin{align*}
\E[|\hat u_n^{naive}-u_\alpha|^4]\geq\epsilon^4\Pp\left(\bigcup_{i=1}^n\mathcal E_{i,n}\right)\geq\frac{\epsilon^4\eta}{2}np_{k_n}\geq c_4n^{-1/(2\gamma-1)}.
\end{align*}
The proof is complete with $c = c_4$.

\section{Proof of Theorem~\ref{thm:main}}\label{app:regular-rate-proof}

{\textbf{Proof.}} We first derive a fourth-moment bound for the median selector. We then bound the second moment of $Z(u)-Z(v)$ and use these two bounds to control the remainder in \eqref{eq:l2-linearization}. The constants introduced below may depend on the distribution of the simulation output, $\mathcal U$, $\alpha$, $\gamma$, and $c_q$, but are independent of the sample sizes and the thresholds under consideration. Any additional dependence on a fixed parameter is stated when the constant is introduced.

Let $r_b=b^{-1/(1+2\gamma)}$, and write $\widehat u_b$ for the naive estimator based on $b$ independent randomized samples. According to Proposition~\ref{prop:naive-probability}, $\widehat u_b-u_\alpha=\Op(r_b)$. Therefore, for every fixed $\rho\in(0,1/2)$, there exist constants $A_\rho>0$ and $b_\rho\geq1$ such that for any $b \geq b_\rho$, $\Pp\left(|\widehat u_b-u_\alpha|>A_\rho r_b\right)\leq\rho$. Both constants may depend on $\rho$, but neither depends on $b$.

Consider either training fold of size $s$, and write $\tilde u$ for its median selector. Each of its $q_s$ blocks contains $b_s=\lfloor s/q_s\rfloor$ independent randomized samples. Since $q_s\sim c_q\log s$, we have $b_s\to\infty$. Thus, for all sufficiently large $s$, the preceding probability bound applies to each block. Write $\widehat u_j$ for the estimate from block $j$, and define $\xi_j=\mathbf1\left\{|\widehat u_j-u_\alpha|>A_\rho r_{b_s}\right\}$ for $j=1,...,q_s$. The variables $\xi_1,...,\xi_{q_s}$ are independent and satisfy $\Pp(\xi_j=1)\leq\rho$. Because $q_s$ is odd, $|\tilde u-u_\alpha|>A_\rho r_{b_s}$ requires at least $(q_s+1)/2$ block estimates to lie outside this neighborhood. Consequently, the Chernoff bound gives
\begin{align*}
    \Pp\left(|\tilde u-u_\alpha|>A_\rho r_{b_s}\right)\leq\Pp\left(\sum_{j=1}^{q_s}\xi_j\geq q_s/2\right)\leq\inf_{\lambda>0}e^{-\lambda q_s/2}(1-\rho+\rho e^\lambda)^{q_s}=\exp(-q_sD_\rho),
\end{align*}
where $D_\rho=\frac12\log\frac{1/2}{\rho}+\frac12\log\frac{1/2}{1-\rho}$.
Since $D_\rho\to\infty$ as $\rho\downarrow0$, fix $\rho$ such that $c_qD_\rho>a_\gamma$, and then choose a fixed $\tau$ with $a_\gamma<\tau<c_qD_\rho$. The relation $q_s/\log s\to c_q$ implies that $q_sD_\rho\geq\tau\log s$ for all sufficiently large $s$. In particular, the preceding probability is at most $s^{-\tau}$.

Let $D_{\mathcal U}=\overline u-\underline u$, and define the event $G_s=\{|\tilde u-u_\alpha|\leq A_\rho r_{b_s}\}$. Since both $\tilde u$ and $u_\alpha$ belong to $\mathcal U$, we have
\begin{align*}
    \E[|\tilde u-u_\alpha|^4]=\E[|\tilde u-u_\alpha|^4\mathbf1_{G_s}]+\E[|\tilde u-u_\alpha|^4\mathbf1_{G_s^c}]\leq A_\rho^4b_s^{-a_\gamma}+D_{\mathcal U}^4\Pp(G_s^c)\leq A_\rho^4b_s^{-a_\gamma}+D_{\mathcal U}^4s^{-\tau}.
\end{align*}
Moreover, $q_s\leq2c_q\log s$ and $b_s\geq s/(2q_s)\geq s/(4c_q\log s)$ for all sufficiently large $s$. Since $\tau>a_\gamma$, we may therefore take $C_{\mathrm{med}}=A_\rho^4(4c_q)^{a_\gamma}+D_{\mathcal U}^4$ to obtain for all sufficiently large $s$,
\begin{equation}\label{eq:median-fourth}
    \E[|\tilde u-u_\alpha|^4]
    \leq C_{\mathrm{med}}\left(\frac{\log s}{s}\right)^{a_\gamma}.
\end{equation}
The same constant applies to the two training folds. In particular, $a_\gamma>1$ implies that this fourth moment is $o(s^{-1})$.

Next, we derive a bound for $\E[\{Z(u)-Z(v)\}^2]$. For $r\in\{0,1,3\}$, define $M_{f,r}=\sup_{m\geq1}\int_{\R}|z|^r p_{m,0}(z)dz$. These three constants are finite by Assumption~\ref{ass:regular_condition} and are independent of $m$, $k$, $u$, and $v$. For the half averages $A_k$ and $B_k$ defined in Appendix~\ref{app:failure}, put $m=2^{k-1}$. The bound in Appendix~\ref{app:fixed-threshold-proof} gives
\begin{equation*}
    \E[\Delta_k(u)^2]\leq m^{-3/2}\int_{\R}|z|^3p_{m,0}(z)dz\leq 2^{3/2}M_{f,3}\,2^{-3k/2}, u\in\mathcal U.
\end{equation*}
It follows from $(x-y)^2\leq2x^2+2y^2$ that
\begin{equation*}
    \E[\{\Delta_k(u)-\Delta_k(v)\}^2]\leq2^{7/2}M_{f,3}\,2^{-3k/2}.
\end{equation*}
This bound controls the increment through the size of the correction itself. We obtain another bound by using the distance between the two thresholds.

The case $u=v$ is immediate, so first consider $0<h=|u-v|\leq1$. Without loss of generality, take $u<v$, and let $I=[u,v]$. Since $\Delta_k(\cdot)$ is $1/2$-Lipschitz, $|\Delta_k(u)-\Delta_k(v)|\leq h/2$. Furthermore, if $\Delta_k(u)\ne\Delta_k(v)$, then the interval between $A_k$ and $B_k$ intersects $I$. With $R_k=\max\{|A_k-L|,|B_k-L|\}$, this implies $R_k\geq\operatorname{dist}(L,I)$. The union bound and the identical distributions of the two half averages therefore give
\begin{align*}
    \Pp\{\Delta_k(u)\ne\Delta_k(v)\}\leq2\Pp\{|A_k-L|\geq\operatorname{dist}(L,I)\}&=2\int_{\R}\int_{u-|z|/\sqrt m}^{v+|z|/\sqrt m}
      f_m(y,z)\,dy\,dz\\
    &\leq2\int_{\R}\left(h+\frac{2|z|}{\sqrt m}\right)p_{m,0}(z)\,dz\leq2M_{f,0}h+4\sqrt2M_{f,1}\,2^{-k/2}.
\end{align*}
Here the equality uses $A_k-L=\tilde Z_m/\sqrt m$, and the next inequality uses the density bound in Assumption~\ref{ass:regular_condition}. Thus, when $h\leq2^{-k/2}$,
\begin{align*}
    \E[\{\Delta_k(u)-\Delta_k(v)\}^2]\leq\frac{h^2}{4}\Pp\{\Delta_k(u)\ne\Delta_k(v)\}\leq\left(\frac{M_{f,0}}{2}+\sqrt2M_{f,1}\right)h^2 2^{-k/2}.
\end{align*}

We now combine the two bounds. Let $k_h=\lfloor\log_2(h^{-2})\rfloor$, so that $2^{-(k_h+1)/2}<h\leq2^{-k_h/2}$. For $k\leq k_h$, use the bound that contains $h^2$; for $k>k_h$, use the bound that contains $2^{-3k/2}$. Since $p_k=(2^\gamma-1)2^{-\gamma k}$ and $K$ is independent of the simulation samples, we obtain
\begin{align*}
    \E\left[\left\{\frac{\Delta_K(u)-\Delta_K(v)}{p_K}\right\}^2\right]
    &=\sum_{k=1}^{\infty}\frac{\E[\{\Delta_k(u)-\Delta_k(v)\}^2]}{p_k}\\
    &\leq\frac{M_{f,0}/2+\sqrt2M_{f,1}}{2^\gamma-1}h^2\sum_{k=1}^{k_h}2^{(\gamma-1/2)k}+\frac{2^{7/2}M_{f,3}}{2^\gamma-1}\sum_{k=k_h+1}^{\infty}2^{-(3/2-\gamma)k}.
\end{align*}
The first sum is zero if $k_h=0$. For every $k_h\geq0$, the geometric-series bounds give
\begin{align*}
    h^2\sum_{k=1}^{k_h}2^{(\gamma-1/2)k}&\leq\frac{h^2 2^{(\gamma-1/2)k_h}}{1-2^{-(\gamma-1/2)}}\leq\frac{h^{3-2\gamma}}{1-2^{-(\gamma-1/2)}},\\
    \sum_{k=k_h+1}^{\infty}2^{-(3/2-\gamma)k}&=\frac{2^{-(3/2-\gamma)(k_h+1)}}{1-2^{-(3/2-\gamma)}}\leq\frac{h^{3-2\gamma}}{1-2^{-(3/2-\gamma)}}.
\end{align*}
The last inequalities follow from $2^{k_h}\leq h^{-2}<2^{k_h+1}$. Define
\begin{equation*}
    C_{\mathrm{corr}}=\frac{1}{2^\gamma-1}\left\{\frac{M_{f,0}/2+\sqrt2M_{f,1}}{1-2^{-(\gamma-1/2)}}+\frac{2^{7/2}M_{f,3}}{1-2^{-(3/2-\gamma)}}\right\}.
\end{equation*}
Both denominators in braces are positive because $1<\gamma<3/2$. The preceding inequalities imply that the weighted correction increment has second moment at most $C_{\mathrm{corr}}h^{3-2\gamma}$.

The base hinge satisfies $|(Y^{(0)}-u)^+-(Y^{(0)}-v)^+|\leq h$. Consequently, with $d=3-2\gamma\in(0,1)$,
\begin{align*}
    \E[\{Z(u)-Z(v)\}^2]\leq2h^2+2C_{\mathrm{corr}}h^d\leq(2+2C_{\mathrm{corr}})h^d,\quad 0<h\leq1.
\end{align*}
To cover $h>1$, let $M_{\mathcal U}=\max\{|\underline u|,|\overline u|\}$ and define $C_Z=\sup_{w\in\mathcal U}\E[Z(w)^2]$. The same second-moment calculation as in Appendix~\ref{app:fixed-threshold-proof} yields
\begin{equation*}
    C_Z\leq2\E[(|Y^{(0)}|+M_{\mathcal U})^2]+\frac{2^{5/2}M_{f,3}}{2^\gamma-1}\sum_{k=1}^{\infty}2^{-(3/2-\gamma)k}<\infty.
\end{equation*}
Thus, for $h>1$, $\E[\{Z(u)-Z(v)\}^2]\leq4C_Z\leq4C_Zh^d$. With the fixed constant $C_{\mathrm{inc}}=\max\{2+2C_{\mathrm{corr}},4C_Z\}$, all cases are covered by
\begin{equation}\label{eq:local-increment}
    \E[\{Z(u)-Z(v)\}^2]\leq C_{\mathrm{inc}}|u-v|^d,\quad u,v\in\mathcal U.
\end{equation}

We now apply \eqref{eq:median-fourth} and \eqref{eq:local-increment} to the error of the proposed estimator. As in Appendix~\ref{app:naive-weak-proof}, let $D_i$ denote the $i$th randomized sample and let $Pg=\E[g(D_1)]$. For fold $\ell$, define $P_\ell g=s^{-1}\sum_{i\in I_\ell}g(D_i)$ and $\delta_\ell=\tilde u_{-\ell}-u_\alpha$. Recall that $H_i(u)=u+c_\alpha Z_i(u)$, so $PH(u)=\Phi(u)$ and $PH(u_\alpha)=v_\alpha$. Adding and subtracting the corresponding expectations gives
\begin{align}\label{eq:fold-decomposition}
    \tilde V_\ell-v_\alpha
    &=P_\ell H(\tilde u_{-\ell})-PH(u_\alpha)\nonumber\\
    &=(P_\ell-P)H(u_\alpha)
      +\{PH(\tilde u_{-\ell})-PH(u_\alpha)\}\nonumber\\
    &\quad+(P_\ell-P)\{H(\tilde u_{-\ell})-H(u_\alpha)\}.
\end{align}
Write $Q_\ell=PH(\tilde u_{-\ell})-PH(u_\alpha)$ for the second term and $T_\ell=(P_\ell-P)\{H(\tilde u_{-\ell})-H(u_\alpha)\}$ for the third term in \eqref{eq:fold-decomposition}. For the first term, $n=2s$ and the two evaluation folds partition all $n$ samples, so
\begin{equation*}
    \frac12\sum_{\ell=1}^2(P_\ell-P)H(u_\alpha)=\frac1n\sum_{i=1}^n\{H_i(u_\alpha)-v_\alpha\}=\frac1n\sum_{i=1}^n\psi_i.
\end{equation*}

Next, we bound $\E[Q_\ell^2]$. Define $C_\Phi=\sup_{u\in\mathcal U,\,u\ne u_\alpha}\frac{\Phi(u)-v_\alpha}{|u-u_\alpha|^2}$. The local expansion in \eqref{eq:asympt_Phi} bounds this ratio near $u_\alpha$. Outside a fixed neighborhood of $u_\alpha$, the numerator is continuous on a compact set and the denominator is bounded away from zero. Hence $C_\Phi<\infty$. Since $u_\alpha$ minimizes $\Phi$, we have $0\leq\Phi(u)-v_\alpha\leq C_\Phi|u-u_\alpha|^2$ for every $u\in\mathcal U$. Therefore, \eqref{eq:median-fourth} gives
\begin{align*}
    \E[Q_\ell^2]=\E[\{\Phi(\tilde u_{-\ell})-v_\alpha\}^2]\leq C_\Phi^2\E[|\delta_\ell|^4]\leq C_\Phi^2C_{\mathrm{med}}\left(\frac{\log s}{s}\right)^{a_\gamma}.
\end{align*}

Finally, we bound $\E[T_\ell^2]$. Let $\mathcal T_{-\ell}=\sigma(D_i:i\in I_{-\ell})$ be the sigma-field generated by the training fold. Conditional on $\mathcal T_{-\ell}$, the threshold $\tilde u_{-\ell}$ is fixed, whereas the evaluation samples remain independent and have their original distribution. Thus, $\E[T_\ell\mid\mathcal T_{-\ell}]=0$. The deterministic increment $\delta_\ell$ in $H_i(\tilde u_{-\ell})-H_i(u_\alpha)$ does not affect its conditional variance. Hence
\begin{align*}
    \E[T_\ell^2\mid\mathcal T_{-\ell}]=\frac{c_\alpha^2}{s}\Var\left(Z_i(\tilde u_{-\ell})-Z_i(u_\alpha)\mid\mathcal T_{-\ell}\right)\leq\frac{c_\alpha^2}{s}\E[\{Z_i(\tilde u_{-\ell})-Z_i(u_\alpha)\}^2\mid\mathcal T_{-\ell}]\leq\frac{c_\alpha^2C_{\mathrm{inc}}}{s}|\delta_\ell|^d,
\end{align*}
where $i$ is any index in $I_\ell$ and the last inequality follows from \eqref{eq:local-increment}. Taking expectations and applying Lyapunov's inequality, followed by \eqref{eq:median-fourth}, yields
\begin{align*}
    \E[T_\ell^2]\leq\frac{c_\alpha^2C_{\mathrm{inc}}}{s}\E[|\delta_\ell|^d]\leq\frac{c_\alpha^2C_{\mathrm{inc}}}{s}\{\E[|\delta_\ell|^4]\}^{d/4}\leq c_\alpha^2C_{\mathrm{inc}}C_{\mathrm{med}}^{d/4}s^{-1}\left(\frac{\log s}{s}\right)^{d/(1+2\gamma)}\leq c_\alpha^2C_{\mathrm{inc}}C_{\mathrm{med}}^{d/4}\left(\frac{\log s}{s}\right)^{a_\gamma}.
\end{align*}
The last inequality holds for $s\geq e$, because $1+d/(1+2\gamma)=a_\gamma$ and $s^{-1}\leq\log s/s$.

Define $R_n=\frac12\sum_{\ell=1}^2(Q_\ell+T_\ell)$. Averaging \eqref{eq:fold-decomposition} over the two folds gives
\begin{equation*}
    \tilde v_n-v_\alpha=\frac1n\sum_{i=1}^n\psi_i+R_n.
\end{equation*}
The triangle inequality in $L_2$ does not require independence between the two folds' error terms. Using the preceding second-moment bounds, we obtain
\begin{align*}
    \{\E[R_n^2]\}^{1/2}\leq\frac12\sum_{\ell=1}^2\left(\{\E[Q_\ell^2]\}^{1/2}+\{\E[T_\ell^2]\}^{1/2}\right)\leq\left(C_\Phi C_{\mathrm{med}}^{1/2}+c_\alpha C_{\mathrm{inc}}^{1/2}C_{\mathrm{med}}^{d/8}\right)\left(\frac{\log s}{s}\right)^{a_\gamma/2}.
\end{align*}
Since $s=n/2$ and $\log s/s\leq2\log n/n$, define $C_{\mathrm{rem}}=2^{a_\gamma}\left(C_\Phi C_{\mathrm{med}}^{1/2}+c_\alpha C_{\mathrm{inc}}^{1/2}C_{\mathrm{med}}^{d/8}\right)^2$.
Then $\E[R_n^2]\leq C_{\mathrm{rem}}\left(\frac{\log n}{n}\right)^{a_\gamma}$ holds for all sufficiently large even $n$. 

The proof is complete.

\section{Proof of Theorem~\ref{thm:inference}}\label{app:variance-proof}

{\textbf{Proof.}} We first prove the convergence in distribution in \eqref{eq:crossfit-clt}. Recall that $\psi_i=H_i(u_\alpha)-v_\alpha$. The randomized samples are independent and identically distributed, and $\E[H_i(u_\alpha)]=\Phi(u_\alpha)=v_\alpha$. Moreover, Proposition~\ref{prop:fixed-threshold} gives $\E[\psi_i^2]=\sigma_\alpha^2<\infty$. Therefore, the i.i.d.\ central limit theorem implies
\begin{equation*}
    \frac{1}{\sqrt n}\sum_{i=1}^n\psi_i\Rightarrow N(0,\sigma_\alpha^2).
\end{equation*}
Let $C_{\mathrm{rem}}$ be the constant obtained in the proof of Theorem~\ref{thm:main}. Since $a_\gamma>1$, the remainder in \eqref{eq:l2-linearization} satisfies $\E[(\sqrt nR_n)^2]=n\E[R_n^2]\leq C_{\mathrm{rem}}n^{1-a_\gamma}(\log n)^{a_\gamma}\longrightarrow0$. Thus, $\sqrt nR_n\to0$ in probability. Combining this result with \eqref{eq:l2-linearization} and Slutsky's theorem gives
\begin{equation*}
    \sqrt n(\tilde v_n-v_\alpha)=\frac{1}{\sqrt n}\sum_{i=1}^n\psi_i+\sqrt nR_n\Rightarrow N(0,\sigma_\alpha^2).
\end{equation*}

Next, we prove consistency of $\hat\sigma_n^2$. Put $W_i=Z_i(u_\alpha)$ for $i=1,...,n$. For $\ell=1,2$, let $\mathcal T_{-\ell}=\sigma(D_i:i\in I_{-\ell})$ be the $\sigma$-field generated by the training fold, and define $\delta_\ell=\tilde u_{-\ell}-u_\alpha$ and $D_{\ell i}=Z_i(\tilde u_{-\ell})-W_i$ for $i\in I_\ell$. Here $D_i$ denotes the whole randomized sample, as in Appendix~\ref{app:naive-weak-proof}, whereas $D_{\ell i}$ denotes the difference between its evaluations at the two thresholds. Recall $d=3-2\gamma\in(0,1)$ and the constants $C_{\mathrm{med}}$ and $C_{\mathrm{inc}}$ in \eqref{eq:median-fourth} and \eqref{eq:local-increment}, respectively. The selected threshold $\tilde u_{-\ell}$ is $\mathcal T_{-\ell}$-measurable and is independent of the samples indexed by $I_\ell$. Consequently, \eqref{eq:local-increment} gives
\begin{align*}
    \E\left[\frac{1}{s}\sum_{i\in I_\ell}D_{\ell i}^2\,\middle|\,\mathcal T_{-\ell}\right]=\frac{1}{s}\sum_{i\in I_\ell}\E\left[\{Z_i(\tilde u_{-\ell})-Z_i(u_\alpha)\}^2\,\middle|\,\mathcal T_{-\ell}\right]\leq C_{\mathrm{inc}}|\delta_\ell|^d.
\end{align*}
Taking expectations and applying Lyapunov's inequality and \eqref{eq:median-fourth}, we obtain
\begin{align*}
    \E\left[\frac{1}{s}\sum_{i\in I_\ell}D_{\ell i}^2\right]\leq C_{\mathrm{inc}}\E[|\delta_\ell|^d]\leq C_{\mathrm{inc}}\{\E[|\delta_\ell|^4]\}^{d/4}\leq C_{\mathrm{inc}}C_{\mathrm{med}}^{d/4}\left(\frac{\log s}{s}\right)^{d/(1+2\gamma)}\longrightarrow0.
\end{align*}
It follows from Markov's inequality that $\left(\frac{1}{s}\sum_{i\in I_\ell}D_{\ell i}^2\right)^{1/2}=o_p(1)$.

We now compare the sample standard deviations at $\tilde u_{-\ell}$ and $u_\alpha$. Define $\overline W_\ell=\frac{1}{s}\sum_{i\in I_\ell}W_i$ and $\overline D_\ell=\frac{1}{s}\sum_{i\in I_\ell}D_{\ell i}$. Then $\bar Z_\ell=\overline W_\ell+\overline D_\ell$. Write
\begin{align*}
    S_\ell(u_\alpha)&=\left\{\frac{1}{s-1}\sum_{i\in I_\ell}(W_i-\overline W_\ell)^2\right\}^{1/2},\\
    S_\ell(\tilde u_{-\ell})&=\left\{\frac{1}{s-1}\sum_{i\in I_\ell}\{Z_i(\tilde u_{-\ell})-\bar Z_\ell\}^2\right\}^{1/2}.
\end{align*}
Note that $\sum_{i\in I_\ell}(D_{\ell i}-\overline D_\ell)^2=\sum_{i\in I_\ell}D_{\ell i}^2-s\overline D_\ell^2\leq\sum_{i\in I_\ell}D_{\ell i}^2$. Since $Z_i(\tilde u_{-\ell})-\bar Z_\ell=(W_i-\overline W_\ell)+(D_{\ell i}-\overline D_\ell)$, the reverse triangle inequality for the Euclidean norm implies
\begin{align*}
    |S_\ell(\tilde u_{-\ell})-S_\ell(u_\alpha)|&\leq\left\{\frac{1}{s-1}\sum_{i\in I_\ell}(D_{\ell i}-\overline D_\ell)^2\right\}^{1/2}\\
    &\leq\left\{\frac{1}{s-1}\sum_{i\in I_\ell}D_{\ell i}^2\right\}^{1/2}=\left(\frac{s}{s-1}\right)^{1/2}\left(\frac{1}{s}\sum_{i\in I_\ell}D_{\ell i}^2\right)^{1/2}=o_p(1).
\end{align*}

At the fixed threshold $u_\alpha$, the variables $W_i$ are i.i.d.\ and have a finite second moment by Proposition~\ref{prop:fixed-threshold}. Hence, the laws of large numbers for $W_i$ and $W_i^2$ give $\overline W_\ell\longrightarrow\E[W_1]$ and $\frac{1}{s}\sum_{i\in I_\ell}W_i^2\longrightarrow\E[W_1^2]$ in probability. Therefore,
\begin{align*}
    S_\ell^2(u_\alpha)=\frac{s}{s-1}\left\{\frac{1}{s}\sum_{i\in I_\ell}W_i^2-\overline W_\ell^2\right\}\longrightarrow\E[W_1^2]-\{\E[W_1]\}^2=\Var Z(u_\alpha)\quad\text{in probability}.
\end{align*}
Combining this convergence with the preceding bound on the difference of the sample standard deviations gives $S_\ell(\tilde u_{-\ell})\longrightarrow\{\Var Z(u_\alpha)\}^{1/2}$ and $S_\ell^2(\tilde u_{-\ell})\longrightarrow\Var Z(u_\alpha)$ in probability. Both folds have the same probability limit; independence between these two sample variances is not required. Since $n-2=2(s-1)$, the definition of $\hat\sigma_n^2$ now yields $\hat\sigma_n^2=\frac{c_\alpha^2}{2}\{S_1^2(\tilde u_{-1})+S_2^2(\tilde u_{-2})\}\longrightarrow c_\alpha^2\Var Z(u_\alpha)=\sigma_\alpha^2$ in probability. This proves the second assertion in \eqref{eq:crossfit-clt}.

The proof is complete.

\end{document}